# Thermodynamic, kinetic and sensory constraints on stationary correlations in physical memory

Andrey V. Dobrynin* [1)] and Anastasia Stroujkova[2)]

[1)] *Department of Chemistry, University of North Carolina, Chapel Hill, NC, 27599, United States*

[2)] *SeisLogic, LLC, Chapel Hill, NC, 27599, United States*

**Abstract:** From cellular sensing to artificial sensors, predicting a changing environment requires maintaining information about its present state. We develop a framework that connects this task to the energy supply, response speed, and sensory access of a physical memory. It determines which stationary correlations can be sustained between a finite-state system and an independently evolving Markov environment. Environmental changes continually erode these correlations, requiring system transitions to restore them. Combining the resulting information-maintenance cost with a limit on transition rates yields a lower bound on the chemical power required to sustain a prescribed correlation. For a directly observed symmetric binary environment, a two-state chemical memory attains this bound. Additional memory states cannot reduce the minimum power at fixed predictive information. When sensing occurs through a stochastic receptor, information availability imposes a further constraint. We maximize predictive information for an explicit two-state receptor-driven memory at fixed chemical power and response-rate limit, while the complete receptor history bounds the information available to any causal memory. The constructed target correlations satisfy the energetic and kinetic conditions yet require more predictive information than the receptor history contains. These results identify three distinct constraints on physical prediction: the power needed to maintain information, the speed needed to respond to environmental changes, and the information accessible through sensing. Energetic and kinetic feasibility alone therefore does not guarantee physical realizability.

e-mail: avd@email.unc.edu

# 1. Introduction

How fast can a physical system learn about its surroundings, and how reliably can it retain that information as conditions change? Here, we use “learning” in a general physical sense: the acquisition of information through the development of correlations between a system and its environment. A receptor, for example, acquires information about the surrounding chemical concentration because its probability of being occupied depends on that concentration. As the environment evolves, previously acquired information becomes outdated, and the system must continually renew these correlations. Its ability to do so depends on the energy available to drive its response, the speed of its transitions, and the environmental signals accessible through its physical interactions. These factors jointly determine which correlations the system can sustain, even in a stationary state where the system’s statistical properties remain constant in time.

The energetic requirements of learning are constrained by nonequilibrium thermodynamics, which relates changes in work and entropy production to the acquisition and use of information [1, 2]. For a system continuously coupled with an evolving environment, the relevant question is how much energy is required to replenish the lost information as the environment changes. Information balances for responding systems address this question by relating entropy production to the rates at which correlations are created and destroyed [3, 4]. These relations constrain the energetic cost of maintaining information about the environment. They do not, however, determine whether the system can acquire that information through its interactions or respond rapidly enough to keep it up to date.

Furthermore, the energy required to process information depends on how the processing is physically implemented. Boyd, Mandal, and Crutchfield [5] showed how processing information in separate modules can lead to additional energy dissipation, while Kolchinsky and Wolpert [6] derived bounds on work and entropy production in a system with restricted external control. Trade-offs between energy, speed, and accuracy have been worked out for specific biochemical tasks, including sensory adaptation [7] and kinetic proofreading [8]. Finite-time operation introduces an additional thermodynamic cost: faster processes generally require larger dissipation [9], and the minimum work required to reset a bit exceeds the Landauer limit when the reset must be completed in finite time [10].

The role of transition activity in limiting dissipation has been established through bounds involving probability currents and dynamical activity [11] and through thermokinetic relations [12]. Related developments connect minimum dissipation and stochastic speed limits to optimal transport [13] and generalized measures of activity [14]. Dynamical activity also constrains how rapidly time-dependent correlations can change [15]. These results provide a basis for examining the additional dissipation required when a memory must continually compensate for environmental changes at a finite response rate.

The importance of receptor history has likewise been recognized in studies of sensing and physical memory. Hartich, Barato, and Seifert [16] distinguished information in a receptor’s current state from information available in its complete history. Studies of biochemical networks have explored resource allocation, response times, and adaptation [17-19], information transfer through successive sensing and memory stages [20], and the distinction between information-acquisition rate and sensing accuracy [21]. For prediction, the usefulness of stored information depends on how much it reveals about future environmental conditions. Still et al. [22] connected dissipation to stored information that does not contribute to prediction, while predictive rate–distortion and cost–information trade-offs have been analyzed in related settings [23-25].

More recently, Nicoletti and Busiello [26] examined how accessible variables transmit information about hidden environmental degrees of freedom under an energetic constraint. Nicoletti, Di Terlizzi, and Busiello [27] developed strategies for adjusting a chemical readout using estimates of information and dissipation obtained from partially observed trajectories. These studies show how restricted observations shape the energetic efficiency of sensing and motivate a complementary question: whether a prescribed stationary correlation can be established through the available observation channel.

In this paper, we ask whether satisfying an energetic maintenance bound and a finite response bound is sufficient for a stationary correlation to be physically realizable. The answer is no. We distinguish three tests: (i) a *thermodynamic* condition specifying the minimum power required to replenish information erased by environmental dynamics; (ii) a *kinetic* condition imposed by finite stationary probability flow; and (iii) a *sensory accessibility* condition imposed by the observation channel through which environmental information enters the system.

The first two conditions are not simply additive. A prescribed net probability current can be carried with little dissipation by frequent forward and reverse transitions, but not when the transition rates are capped. Combining the two conditions therefore gives a stricter lower bound on chemical power. It reduces to the information flow cost for fast response, exceeding this value by a correction that scales inversely with the maximum rate, and diverges at the kinetic accuracy limit. For a binary environment observed directly, a two-state chemical memory reaches the bound. A convexity property further shows that distributing the same predictive information over more memory states cannot lower the required power.

We also consider a system which senses fluctuating environmental conditions through a receptor. The system responds only to receptor occupancy and has no direct access to the underlying environmental state. For an explicit two-state receptor driven memory, we determine the maximum predictive information attainable at fixed chemical power and response-rate allowance. The complete receptor history provides a separate upper bound on the predictive information available to any causal downstream memory. We then construct target correlated states that satisfy the combined energetic and response-speed test but require more predictive information than the receptor history provides. Such target states cannot be established by any causal memory driven solely by that receptor record. Thus, optimization of a realizable memory and the architecture independent history bound distinguish limitations of a particular memory design from those imposed by restricted sensory access.

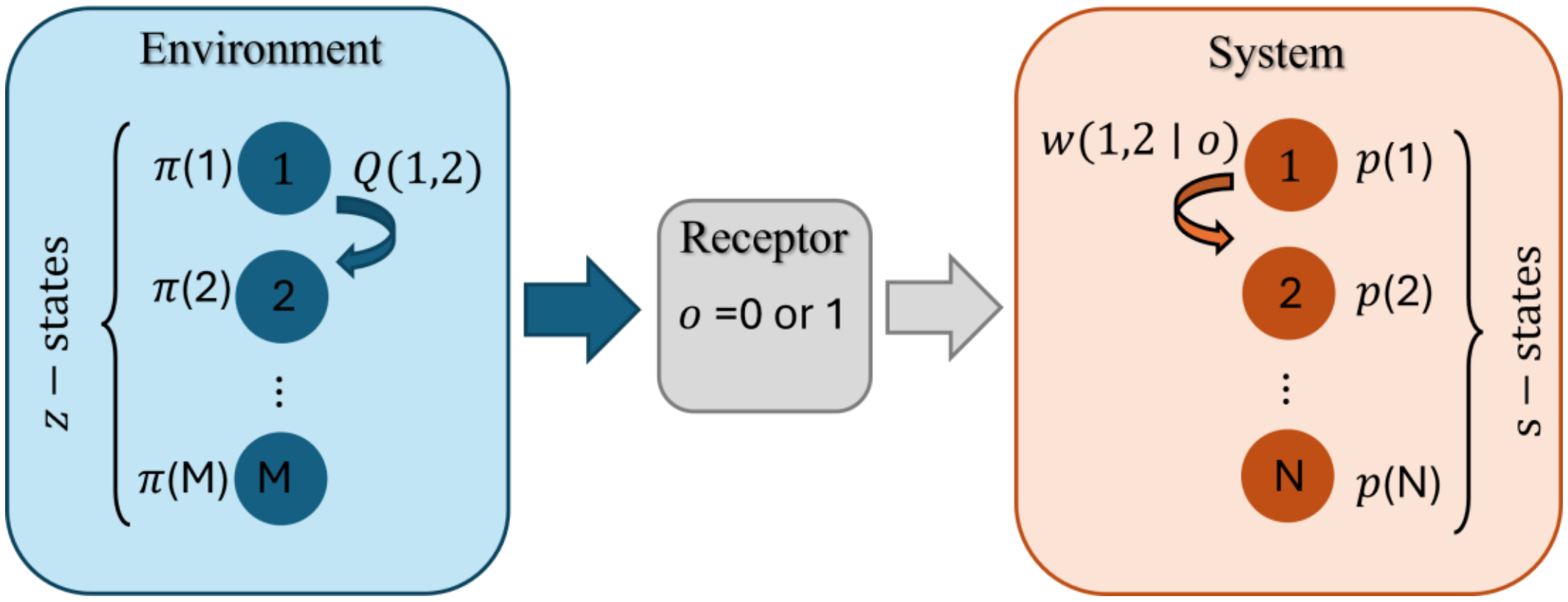

**Figure 1. Schematic of the environment-receptor-system architecture.** The environment occupies one of $M$ states $z$ with stationary probability $\pi(z)$ and transition rates $Q(z, z')$. It is associated with a binary sensor state $o = 0,1$, which provides input to the system. The system occupies one of $N$ states $s$, with stationary probability $p(s)$, and undergoes transitions with rates $w(s, s' \mid o)$ determined by the current receptor state.

## 2. Model and entropy production

Consider a system in contact with an evolving environment (**Figure 1**). The system has $N$ internal states, labeled by $s = 1, \ldots, N$, while the environment has $M$ states, labeled by $z = 1, \ldots, M$, representing different external conditions. For example, $z$ may label different concentrations of a signaling molecule spanning the range from the lowest to the highest concentration. The environment could switch randomly between these states. For two different states $z$ and $z'$, $Q(z, z')$ is the transition probability per unit time such that the probability of changing a state from $z$ to $z'$ during a short time interval $\Delta t$ is $Q(z, z')\Delta t$. These probabilities depend on the current environmental state, not on its previous history or the system’s internal state.

The stationary probability $\pi(z)$ gives the fraction of time the environment spends in state $z$. At steady state, the total probability flow into each environmental state equals the flow out:

$$\sum_{z' \neq z} \pi(z')Q(z', z) = \pi(z) \sum_{z' \neq z} Q(z, z'). \tag{1}$$

Together with the normalization condition

$$\sum_{z} \pi(z) = 1, \tag{2}$$

this balance determines $\pi(z)$from the transition probabilities $Q(z, z')$.

The system senses the environment through an observable variable $o$. For example, $o$ may describe the state of a receptor, taking the value $0$ when the receptor is empty and $1$ when a signaling molecule is bound to it. The transition probability per unit time from state $s$ to state $s'$, given the observed value $o$, is denoted by $w(s, s' \mid o)$. This probability depends on the environment only through $o$. Thus, different environmental conditions that produce the same value of $o$ lead to the same system transition probabilities. A system responding only to whether a receptor is occupied cannot directly distinguish different signaling molecule concentrations while the receptor remains occupied. Direct access to the environmental state corresponds to choosing $o = z$.

A change between two internal states can occur through different physical mechanisms, which we call transition channels. For example, two channels may involve different chemical reactions. To describe the energy exchanged during these transitions, we associate each forward channel $c$, taking the system from state $s$ to state $s'$, with a reverse channel $\bar{c}$. Their transition probabilities per unit time are

$$w_c(s, s' \mid o) = b_c(o)\exp(F_c/2), \qquad w_{\bar{c}}(s', s \mid o) = b_c(o)\exp(-F_c/2), \tag{3}$$

where

$$F_c = \frac{E_s - E_{s'} + \Delta\mu_c}{k_B T}. \tag{4}$$

Here, $E_s$ and $E_{s'}$ are the energies of the initial and final system states, and $\Delta\mu_c$ is the chemical work supplied during the forward transition. The dimensionless quantity $F_c$ determines the preference for the forward transition over its reverse with their probability ratio being $\exp(F_c)$. The prefactor $b_c(o)$ has units of inverse time and defines how fast transitions through this channel occur.

We assume that the environment changes only $b_c(o)$, while the state energies and chemical work remain fixed. Physically, the observed environmental quantity controls how fast a transition occurs without changing its energetic driving force. Setting $b_c(o) = 0$ prevents both the forward and reverse transitions through that channel. Different values of $o$ can nevertheless activate different channels that favor opposite changes in the system state. The total transition probability per unit time

$$w(s, s' \mid o) = \sum_{c} w_c(s, s' \mid o) \tag{5}$$

is the sum of the contributions from all channels taking the system from $s$ to $s'$.

At steady state,$u(s, z)$ is the probability of finding the system in internal state $s$ and the environment in state $z$. The probability of observing system state $s$ is

$$p(s) = \sum_{z} u(s,z). \tag{6}$$

Given that the system is in state $s$, the probability that the environment is in state $z$ is

$$\rho(z \mid s) = \frac{u(s,z)}{p(s)}, \qquad \sum_{s} p(s)\rho(z \mid s) = \pi(z). \tag{7}$$

The conditional probability $\rho(z \mid s)$ is defined for system states with $p(s) > 0$. If the system and environment are independent, $\rho(z \mid s) = \pi(z)$ for every $s$. Differences between these distributions therefore indicate that the system state carries information about the environment. When the system serves as a memory, $\rho(z \mid s)$ describes what can be inferred about the environment by reading that memory.

We consider operation after the influence of the initial preparation has disappeared and the system and environment have reached a unique steady state. The system receives environmental information only through the observed variable $o$ and its history. Its internal random fluctuations provide no additional source of environmental information. Thus, the information stored in the system is acquired during operation, rather than supplied through correlations imposed during its initial preparation.

System transitions exchange heat with the environment at temperature $T$. We denote the associated entropy flow into the environment by $\dot{S}_{\mathrm{env}}$, taken as positive when the environment receives heat. To calculate this flow, we first determine how frequently each transition occurs and how much heat it transfers.

The stationary joint probability $u(s,z)$ describes the probability of finding the system in state $s$ and the environment in state $z$. The transition channels are labeled by $c = 1, \ldots, N_{\mathrm{ch}}$, where $N_{\mathrm{ch}}$ is the number of available channels. Given these states, the probability that the system changes from $s$ to $s'$ through channel $c$ during a sufficiently short interval $\Delta t$ ($\Delta t \to 0$) is

$$w_c(s,s' \mid o)\,\Delta t, \tag{8}$$

where $o$ is the observed variable associated with environmental state $z$. Consequently, the probability of finding the combined system in $(s,z)$ and then observing this transition is

$$u(s,z)\,w_c(s,s' \mid o)\,\Delta t. \tag{9}$$

Thus, $u(s,z)w_c(s,s' \mid o)$ gives the average number of these transitions per unit time.

During a forward transition, the system energy changes by $E_{s'} - E_s$, while the chemical process supplies work $\Delta\mu_c$. Energy conservation gives the heat transferred to the environment,

$$q_c(s,s') = \Delta\mu_c - (E_{s'} - E_s). \tag{10}$$

The entropy transferred to the environment during this transition through channel $c$ is

$$S_{\mathrm{env},c} = \frac{q_c(s,s')}{T} = \frac{E_s - E_{s'} + \Delta\mu_c}{T}. \tag{11}$$

Combining eqs 3 and 4, we obtain the following relation between this entropy transfer and the ratio of the forward and reverse transition rates:

$$\frac{w_c(s,s' \mid o)}{w_{\bar{c}}(s',s \mid o)} = e^{F_c}, \qquad F_c = \frac{E_s - E_{s'} + \Delta\mu_c}{k_B T}. \tag{12}$$

The entropy transferred to the environment in a single transition is therefore

$$S_{\mathrm{env},c} = k_B \ln \frac{w_c(s,s' \mid o)}{w_{\bar{c}}(s',s \mid o)}. \tag{13}$$

Multiplying this entropy change by the frequency of the corresponding transition and summing over all states and channels gives the mean rate of entropy transfer to the environment:

$$\dot{S}_{\mathrm{env}} = k_B \sum_{z} \sum_{s \neq s'} \sum_{c} u(s,z)\, w_c(s,s' \mid o) \ln \frac{w_c(s,s' \mid o)}{w_{\bar{c}}(s',s \mid o)}. \tag{14}$$

The sum over channels includes all mechanisms taking $s$ to $s'$. Forward and reverse transitions are counted separately, each with its own frequency and signed entropy transfer, so no factor of $1/2$ is needed. Closed channels contribute zero.

Accounting for each channel separately is essential. An example is a protein switching between an inactive and an active form by two enzymes: a kinase activates it by transferring a phosphate group from ATP, and a phosphatase deactivates it by hydrolysis. The two reactions are separate channels connecting the same pair of states, and each has its own reverse: the reverse of kinase activation is the return of the phosphate to ADP, not the phosphatase reaction. Because the heat released depends on which channel carries a transition, the rate relation in eq 12 holds for each channel separately rather than for the total rate between two states. If only total rates were retained, a cycle in which the kinase activates the protein and the phosphatase deactivates it would appear to have no effect, although each turn hydrolyzes one ATP molecule. Such cycles hold the system away from equilibrium, and this is how chemical power sustains its correlation with the environment.

Expressing the entropy transfer in terms of the energy exchanged during each transition gives

$$T\dot{S}_{\mathrm{env}} = \sum_{z} \sum_{s \neq s'} \sum_{c} u(s,z)\, w_c(s,s' \mid o)[E_s - E_{s'} + \Delta\mu_c]. \tag{15}$$

The terms involving state energies are related to the change in the mean system energy,

$$\frac{d\langle E \rangle}{dt} = \sum_{z} \sum_{s \neq s'} \sum_{c} u(s,z)\, w_c(s,s' \mid o)(E_{s'} - E_s). \tag{16}$$

Environmental transitions do not contribute to this expression because they leave $s$ unchanged and the energies $E_s$ are independent of $z$. Defining the net chemical power supplied to the system as

$$\dot{W}_{\mathrm{chem}} = \sum_{z} \sum_{s \neq s'} \sum_{c} u(s,z)\, w_c(s,s' \mid o)\, \Delta\mu_c, \tag{17}$$

we obtain the relation between the system’s energy balance and the rate of entropy transfer to the environment

$$T\dot{S}_{\text{env}} = \dot{W}_{\text{chem}} - \frac{d\langle E\rangle}{dt}. \tag{18}$$

At steady state, $d\langle E\rangle/dt = 0$, and hence

$$\dot{S}_{\text{env}} = \frac{\dot{W}_{\text{chem}}}{T}. \tag{19}$$

Here, chemical work changes sign for the reverse channel, so $\dot{W}_{\text{chem}}$ is the net power supplied. This accounting includes only heat exchanged during system transitions. It excludes the costs of maintaining environmental fluctuations, operating the receptor, controlling transition barriers, or reading the system’s output. Accordingly, $\dot{S}_{\text{env}}$ is not the total entropy production of the combined system and environment.

## 3. Thermodynamic maintenance constraint

The energy balance in eq 19 can be connected to the information carried by the system state. As the environment changes, previously established correlations become less informative. Maintaining a stationary amount of information therefore requires the system to acquire information at the same average rate at which environmental dynamics removes it.

The mutual information between the system state $S$ and environmental state $Z$, described by distribution functions $p(s)$ and $\pi(z)$, respectively, is written as follows

$$I(S;Z) = \sum_{s,z} u(s,z) \ln \frac{u(s,z)}{p(s)\pi(z)} = \sum_{s} p(s) \sum_{z} \rho(z \mid s) \ln \frac{\rho(z \mid s)}{\pi(z)}. \tag{20}$$

Natural logarithms are used throughout, so information is measured in nats. System and environmental transitions change different coordinates, so the rate of change of mutual information separates into two contributions

$$\frac{dI(S;Z)}{dt} = \dot{I}(\text{S}) + \dot{I}(\text{Z}). \tag{21}$$

Here, the contribution from system transitions is equal to

$$\dot{I}(\text{S}) = \sum_{z} \sum_{s \neq s'} \sum_{c} u(s,z) w_c(s,s' \mid o) \ln \frac{\rho(z \mid s')}{\rho(z \mid s)}, \tag{22}$$

and $\dot{I}(\text{Z})$ denotes the rate of change of mutual information due to environmental transitions, which change $Z$ while leaving $S$ unchanged.

The irreversible entropy production associated with system transitions is nonnegative. Pairing each channel with its reverse gives

$$\dot{S}_{irr}(\text{S}) = k_B \sum_{z} \sum_{s \neq s'} \sum_{c} u(s,z) w_c(s,s' \mid o) \ln \frac{u(s,z) w_c(s,s' \mid o)}{u(s',z) w_{\bar{c}}(s',s \mid o)} \geq 0 \tag{23}$$

Because both directions appear in the sum, each pair contributes a nonnegative term proportional to $(x-y)\ln(x/y)$. Writing $u(s,z) = p(s)\rho(z \mid s)$ separates the logarithm into the transition-rate ratio, the system-probability ratio, and the conditional-probability ratio. The result reads

$$\dot{S}_{irr}(\mathrm{S}) = \dot{S}_{\mathrm{env}} + k_B \frac{dH(S)}{dt} - k_B \dot{I}(\mathrm{S}) \geq 0, \tag{24}$$

where we introduced the system’s Shannon entropy

$$H(S) = -\sum_{s} p(s) \ln p(s) \tag{25}$$

which measures the uncertainty in the system state. Its time derivative describes the change in this uncertainty, whereas $\dot{I}(S)$ describes the change in system–environment correlations caused by system transitions.

To calculate the rate at which environmental dynamics removes information, consider an ensemble of systems in a specified state $s$. The environmental states in this ensemble are distributed according to $\rho(z \mid s)$. This distribution differs from $\pi(z)$ when knowing the system state provides information about the environment.

We now consider how this information changes if system transitions are temporarily suppressed while the environment continues to evolve. Each system retains its state $s$, but environmental transitions change the conditional distribution $\rho(z \mid s)$. Because environmental dynamics is independent of the system state, these transitions follow the same rates $Q(z,z')$ as before. Defining the diagonal elements

$$Q(z,z) = -\sum_{z' \neq z} Q(z,z'), \tag{26}$$

we can write the initial evolution of the conditional distribution as

$$\begin{aligned} \left.\frac{d\rho_t(z \mid s)}{dt}\right|_{t=0} &= \sum_{z' \neq z} [\rho(z' \mid s)Q(z',z) - \rho(z \mid s)Q(z,z')] \\ &= [\rho(\cdot \mid s)Q](z). \end{aligned} \tag{27}$$

The first term accounts for transitions into environmental state $z$, and the second accounts for transitions out of it. Here, $t = 0$ corresponds to the instant when system transitions are suppressed, so that $\rho_0(z \mid s) = \rho(z \mid s)$.

The information supplied by observing state $s$ is quantified by the relative entropy

$$D[\rho(\cdot \mid s) \parallel \pi] = \sum_{z} \rho(z \mid s) \ln \frac{\rho(z \mid s)}{\pi(z)}. \tag{28}$$

It vanishes when $\rho(z \mid s) = \pi(z)$, because observing $s$ then gives no additional information about the environment. Its average over system states is the mutual information in eq 20.

Under environmental dynamics alone, this relative entropy cannot increase: the environment evolves while the system retains an increasingly outdated record. Differentiating eq 28 gives

$$\left.\frac{d}{dt} D[\rho(\cdot \mid s) \parallel \pi]\right|_{t=0} = \sum_{z} \left.\frac{d\rho_t(z \mid s)}{dt}\right|_{t=0} \ln \frac{\rho(z \mid s)}{\pi(z)} \tag{29}$$

The additional term from differentiating $\rho_t ln\rho_t$ vanishes because the conditional distribution is normalized.

Substituting eq 27, we obtain the initial information-decay rate

$$D_Q[\rho(\cdot \mid s)] = -\sum_{z} [\rho(\cdot \mid s)Q](z) \ln \frac{\rho(z \mid s)}{\pi(z)} \geq 0. \tag{30}$$

Nonnegativity follows from the decrease of relative entropy under Markov evolution with stationary distribution $\pi(z)$. It does not require detailed balance. This quantity measures how rapidly environmental changes reduce the information associated with system state $s$. It has units of nats per unit time and does not represent the entropy produced by the processes driving the environment. In particular, it vanishes when $\rho(z \mid s) = \pi(z)$, even if the environmental dynamics itself remains dissipative.

Environmental transitions leave the probabilities $p(s)$ unchanged. Averaging eq 30 over system states therefore gives the rate at which these transitions reduce the mutual information:

$$\ell = \sum_{s} p(s) D_Q[\rho(\cdot \mid s)], \qquad \dot{I}(\mathrm{Z}) = -\ell. \tag{31}$$

At steady state, $H(S)$ and $I(S; Z)$ are constant such that eqs 21, 24, and 19 give

$$\dot{I}(\mathrm{S}) = \ell, \qquad \dot{S}_{\mathrm{env}} \geq k_B \ell, \qquad \dot{W}_{\mathrm{chem}} \geq k_B T \ell. \tag{32}$$

Thus, maintaining stationary correlations requires the system to continually replace information lost as the environment changes. Although the mutual information remains constant at steady state, this constancy reflects a balance between two ongoing processes: environmental transitions remove information at rate $\ell$, while system transitions restore it at the same average rate. The chemical work supplies the energy required to sustain this response.

Eq 32 places a lower bound on the power needed to maintain a prescribed correlation. This bound depends on how rapidly the environment makes the stored information outdated. Two systems can carry the same amount of information about their respective environments yet require different maintenance powers if those environments evolve on different timescales. For example, multiplying all environmental transition rates by a factor $\lambda$ leaves the stationary distribution $\pi(z)$ unchanged. For a fixed conditional distribution $\rho(z \mid s)$, the stored mutual information is also unchanged, whereas $\ell$, and hence the lower bound on power, increases by the same factor $\lambda$.

The actual power can exceed this lower bound. Combining the stationary energy and information balances gives

$$\dot{W}_{chem} = k_B T \ell + T \dot{S}_{irr}(S) \tag{33}$$

The first term is the lower bound associated with replacing information lost through environmental dynamics. The second term accounts for the additional dissipation accompanying the system’s transitions. Its nonnegativity gives eq 32, but does not imply that the bound can be attained at a finite response rate.

Such relations are part of the established thermodynamics of information flow in bipartite systems [2-4, 21, 28]. Here, eq 32 provides a necessary energetic condition for maintaining a prescribed correlation. It does not determine whether the system can respond fast enough to environmental changes or whether its available observations supply the information required to establish that correlation. These restrictions must also be satisfied, even when sufficient chemical power is available.

The distinction is especially clear in the absence of chemical driving. If every $\Delta\mu_c$ vanishes, all observation-dependent system transition rates share the same equilibrium distribution, proportional to $\exp[-E_s/k_BT]$. Their observation dependence changes kinetic prefactors but not that distribution. The product of the equilibrium system distribution and $\pi(z)$ is then stationary and, by uniqueness, is the joint steady state. The system therefore carries no environmental information under the rate-controlled coupling assumed here. As noted above, this statement does not apply to equilibrium sensing mechanisms in which the environment shifts state energies.

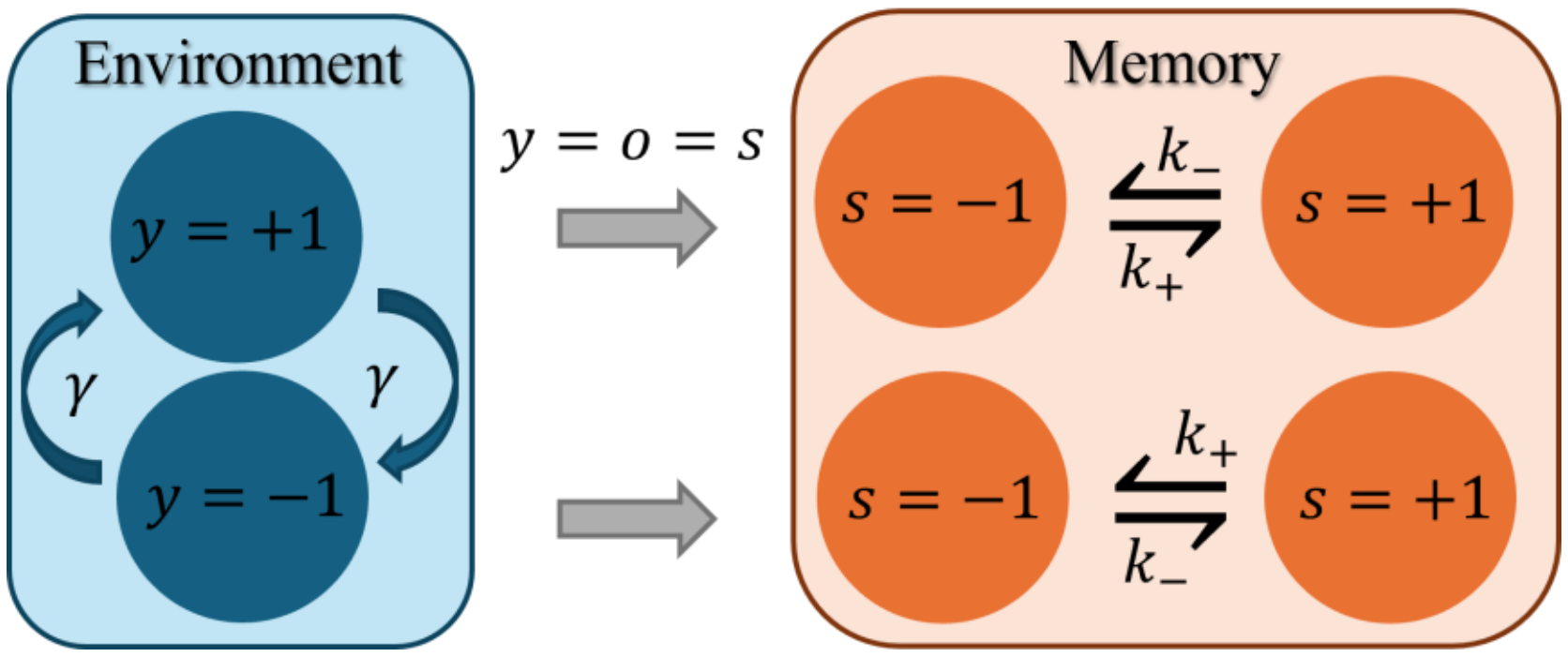

**Figure 2. Schematics of a binary environment coupled directly to a two-state system.** The environment switches between two states $y = \pm 1$ with symmetric transition rate $\gamma$. The system has two states $s = \pm 1$, and directly observes the environmental state, $o = y$. The transition rates between system states are $k_+$ and $k_-$.

## 4. Kinetic constraint

We next examine the constraint imposed by the finite response speed of the system. When the environment changes, a memory that correctly identified the previous condition becomes incorrect until it updates its state. Increasing the chemical driving can favor the correcting transition, but the memory’s ability to follow environmental changes also depends on how quickly that transition occurs.

Consider a memory with direct access to a binary environment (**Figure 2**). The environment has states $y = \pm 1$ and switches in either direction at rate $\gamma$, so that

$$Q(y,-y) = \gamma, \qquad \pi(y) = \frac{1}{2}. \tag{34}$$

The two environmental conditions are therefore equally probable, and the mean time between environmental switches is $\gamma^{-1}$. The memory also has two states, $s = \pm 1$, and directly observes the environmental state, $o = y$. Agreement, $s = y$, means that the memory correctly identifies the current environmental condition, whereas $s = -y$ represents an error.

We assume that the two memory states have equal energy. To favor agreement under either environmental condition, we introduce two chemical channels that drive transitions in opposite directions. When $y = +1$, the active channel favors the transition from $s = -1$ to $s = +1$. When $y = -1$, the other channel is active and favors the transition from $s = +1$ to $s = -1$. In both cases, the correcting transition occurs at rate $k_+$, and its reverse, which takes the memory out of agreement, occurs at rate $k_-$:

$$w(-y, y \mid y) = k_+, \qquad w(y, -y \mid y) = k_-. \tag{35}$$

Thus, the same two rates describe memory updating under both environmental conditions.

Because the memory states have equal energy, the preference for the correcting transition is supplied entirely by chemical work. Taking $\Delta\mu > 0$ to be the chemical work supplied during a correcting transition, eq 12 gives

$$\frac{k_+}{k_-} = \exp\left(\frac{\Delta\mu}{k_B T}\right) = exp(F), \qquad k_- = k_+ \exp(-F). \tag{36}$$

The reverse transition carries chemical work $-\Delta\mu$. Increasing $F$ increases the preference for correcting an error over creating one, but the ratio $k_+/k_-$ alone does not specify how fast the memory responds.

The environment controls which chemical channel is active through the channel prefactors. It changes neither the memory state energies nor the thermodynamic force assigned to either channel. Consequently, an environmental switch leaves the memory state and its energy unchanged, but interchanges agreement and disagreement and activates the channel favoring the new environmental condition. Even when reverse memory transitions are strongly suppressed, the memory requires a finite time to correct an error. The competition between this response time and the environmental switching time produces a kinetic restriction on accuracy.

## 4.1 Stationary accuracy and the response-speed condition

Let $P_c$ be the probability that the memory correctly identifies the environmental state, $s = y$. An incorrect memory becomes correct either through a memory transition at rate $k_+$ or through an environmental switch at rate $\gamma$. Conversely, a correct memory becomes incorrect through a reverse memory transition at rate $k_-$ or an environmental switch at rate $\gamma$. Therefore,

$$\frac{dP_c}{dt} = (k_+ + \gamma)(1 - P_c) - (k_- + \gamma)P_c. \tag{37}$$

At steady state, the rates of entering and leaving the correct configuration balance, giving

$$P_c = \frac{k_+ + \gamma}{k_+ + k_- + 2\gamma}. \tag{38}$$

It is convenient to characterize the memory accuracy by the correlation parameter

$$m \equiv 2P_c - 1 = \frac{k_+ - k_-}{k_+ + k_- + 2\gamma}. \tag{39}$$

Here, $m = 0$ corresponds to chance-level accuracy, $P_c = 1/2$, while $m = 1$ corresponds to perfect agreement. For this two-state system, $m = \langle sy \rangle$, since $sy = +1$ for agreement and $-1$ for disagreement.

The dynamics is unchanged when both signs are reversed, $(s, y) \rightarrow (-s, -y)$. Consequently, the two agreeing configurations have equal probabilities, as do the two disagreeing configurations:

$$u(+1, +1) = u(-1, -1) = \frac{P_c}{2}; \tag{40a}$$

$$u(+1, -1) = u(-1, +1) = \frac{1 - P_c}{2}. \tag{40b}$$

Thus, knowing the memory state assigns probability $(1 + m)/2$ to the matching environmental condition and $(1 - m)/2$ to the opposite condition. Summing over the environmental states gives $p(s) = 1/2$. The conditional environmental distribution is therefore

$$p(s) = 1/2; \; \rho(y \mid s) = \frac{(1 + sym)}{2}. \tag{41}$$

We now extend the finite-response constraint beyond this particular two-state construction. Consider a system with an arbitrary number of internal states and impose an upper bound on the total rate of leaving any state:

$$k_{\text{out}}(s \mid o) = \sum_{s' \neq s} w(s, s' \mid o) \leq k_{\text{max}}. \tag{42}$$

Because each $w(s, s' \mid o)$ includes all channels connecting the two states, this bound limits the total transition rate. It applies to every system state and every value of the observed variable $o$.

At steady state, the probability of each joint state $(s, z)$ remains constant. Environmental transitions and incoming system transitions supply probability to this state, while outgoing transitions remove it. The balance is

$$0 = \sum_{z'} u(s, z')Q(z', z) + \sum_{s' \neq s} u(s', z)w(s', s \mid o) - u(s, z)k_{\text{out}}(s \mid o). \tag{43}$$

The first term represents the net probability flow due to environmental transitions. The second and third terms describe incoming and outgoing system transitions, respectively. At steady state, these contributions sum to zero.

Since the incoming system flow is nonnegative, the net environmental inflow cannot exceed the outgoing system flow. Using $u(s, z) = p(s)\rho(z \mid s)$, dividing by $p(s) > 0$, and applying the rate bound $k_{\text{out}}(s \mid o) \leq k_{max}$, we obtain

$$[\rho(\cdot \mid s)Q](z) \le \rho(z \mid s)k_{\text{out}}(s \mid o) \le k_{max}\rho(z \mid s). \tag{44}$$

Thus, for every occupied system state and every environmental state, the stationary distribution must satisfy

$$[\rho(\cdot \mid s)Q](z) \le k_{\max}\rho(z \mid s). \tag{45}$$

This inequality has a direct physical interpretation. Wherever environmental dynamics produces a net inflow of probability into a joint state, system transitions must remove at least that much probability to maintain stationarity. Their maximum removal rate is limited by the probability already present in that state multiplied by $k_{\max}$. If the environmental inflow exceeds this limit, the prescribed stationary correlation cannot be maintained, regardless of the available chemical power. Eq 45 follows solely from probability conservation and the finite transition-rate bound. It requires no thermodynamic assumption.

For a binary environment, the conditional distribution is written as follows

$$\rho(y \mid s) = \frac{(1 + ym_s)}{2}, \tag{46}$$

where

$$m_s = \sum_{y=\pm 1} y\rho(y \mid s) \tag{47}$$

is the mean environmental state conditioned on memory state $s$. For the symmetric two-state memory in eq 41, $m_s = s\,m$. Since the environment switches in either direction at rate $\gamma$

$$[\rho Q](y) = -\gamma y m_s. \tag{48}$$

Environmental switching therefore removes probability from the more probable environmental state and transfers it to the less probable one. The latter has conditional probability $(1 - |m_s|)/2$ and receives a net environmental inflow $\gamma|m_s|$. Applying eq 45 to this state gives

$$|m_s| \le \frac{\kappa}{\kappa + 2}, \qquad \kappa \equiv \frac{k_{\max}}{\gamma}. \tag{49}$$

The dimensionless ratio $\kappa$ compares the maximum system response rate with the environmental switching rate. Eq 49 applies separately to every occupied memory state, including those of memories with more than two states. Increasing the number of memory states therefore does not remove this restriction on how strongly any individual state can identify the current environmental condition.

For the symmetric two-state memory, setting $k_+ = k_{\max}$ gives

$$m = \frac{\kappa(1 - e^{-F})}{\kappa(1 + e^{-F}) + 2}, \qquad P_c = \frac{1 + m}{2} \le \frac{\kappa + 1}{\kappa + 2}. \tag{50}$$

Increasing chemical driving suppresses reverse transitions but the correcting transition still occurs at a rate no greater than $k_{\max}$. Consequently, errors persist because an environmental switch can make the memory incorrect before it has time to respond. Even in the limit $F \to \infty$,

$$1 - P_c \to \frac{1}{\kappa + 2}. \tag{51}$$

For $\kappa = 3$, the probability of correctly identifying the environment cannot exceed 0.8 regardless of the chemical driving (**Figure 3a**).

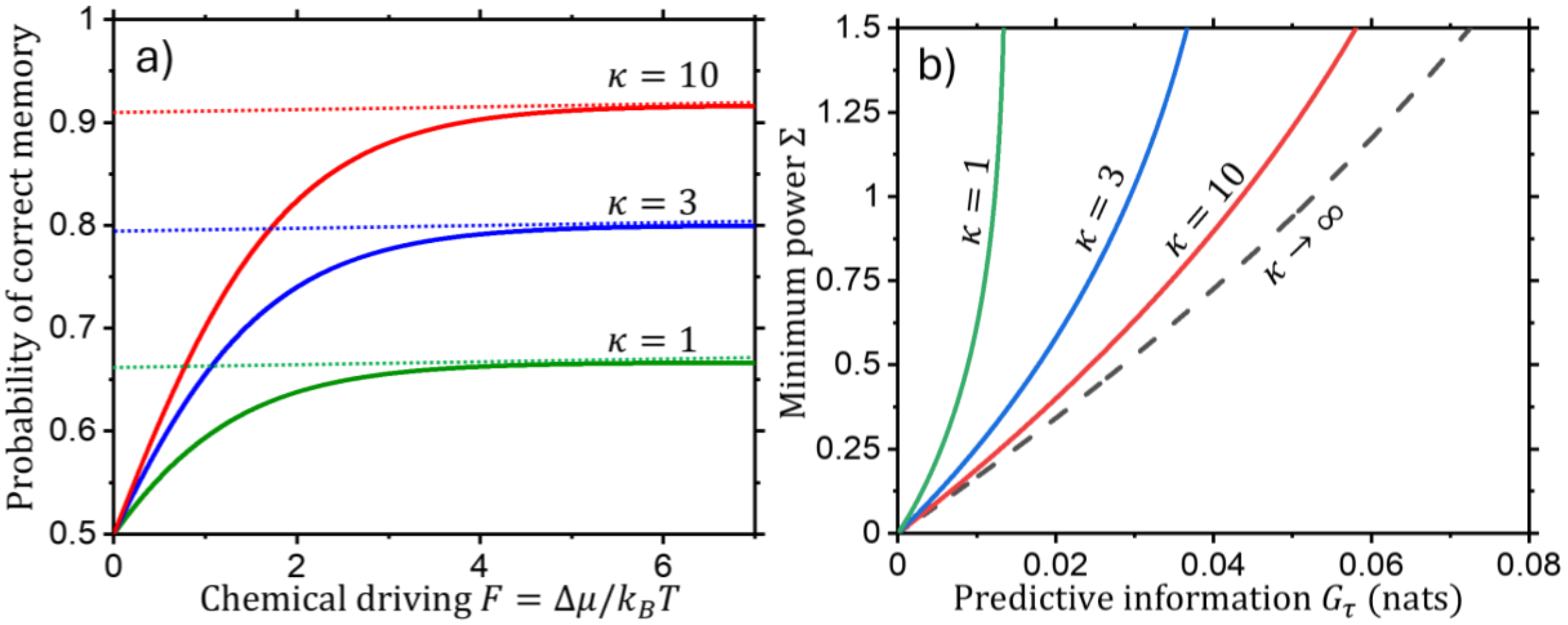

**Figure 3. (a)** Accuracy under direct environmental sensing, calculated using eq 50. The limiting values are shown by dotted lines. **(b)** Minimum dimensionless power at fixed predictive information given by eq 72 for $\gamma\tau = 0.35$. The dashed curve is the maintenance bound.

## 4.2 Chemical power required for stationary correlation

The memory agrees with the current environmental state with probability $P_c = (1 + m)/2$ and disagrees with it with probability $1 - P_c = (1 - m)/2$. A favored memory transition corrects a mismatch and therefore occurs at an average rate $k_+(1 - P_c)$. A reverse transition creates a mismatch and occurs at an average rate $k_-P_c$. These transitions transfer entropy $k_BF$ and $-k_BF$, respectively, to the environment.

At steady state, the net rate at which memory transitions restore agreement must balance the net rate at which environmental switching destroys it. Environmental switching converts agreement into disagreement at rate $\gamma P_c$ and disagreement into agreement at rate $\gamma(1 - P_c)$. This leads to

$$k_+(1 - P_c) - k_-P_c = \gamma[P_c - (1 - P_c)] = \gamma m. \tag{52}$$

The resulting entropy flow into the environment and the dimensionless chemical power are therefore

$$\dot{S}_{\text{env}} = k_BF[k_+(1 - P_c) - k_-P_c] = k_B\gamma mF, \qquad \Sigma \equiv \frac{\dot{W}_{\text{chem}}}{k_BT\gamma} = mF. \tag{53}$$

Environmental switching also erodes the information stored in the memory. For either memory state $s$, the conditional probabilities of the matching and opposite environmental states are $(1 + m)/2$ and $(1 - m)/2$, respectively. Substitution into the general expression for correlation loss gives

$$D_Q[\rho(\cdot|\, s)] = \gamma m \ln\left(\frac{1 + m}{1 - m}\right). \tag{54}$$

Because this expression is the same for both memory states, averaging over $s$ leaves it unchanged. At steady state, memory transitions must replenish information at the same rate, so that

$$\ell = \gamma g(m);\ g(m) = m \ln[(1+m)/(1-m)] \tag{55}$$

The thermodynamic inequality $\dot{S}_{\mathrm{env}} \geq k_B \ell$ thus becomes

$$\Sigma \geq g(m). \tag{56}$$

This bound specifies the minimum dissipation required to compensate for correlation loss caused by environmental switching.

The explicit two-state memory dissipates more than this thermodynamic minimum when its transition rates are bounded. To find the smallest power within this family at a prescribed correlation $m$, we solve eq 39 for the reverse transition rate:

$$k_- = \frac{k_+(1-m) - 2\gamma m}{1+m}. \tag{57}$$

At fixed $m > 0$, increasing $k_+$ increases the ratio $k_-/k_+$, thereby reducing the required driving $F = \ln(k_+/k_-)$ and the power $\Sigma = mF$. The minimum power is therefore obtained by setting $k_+ = k_{\max}$ resulting in

$$\mathit{\Sigma}_2(m;\kappa) = m \ln\frac{\kappa(1+m)}{\kappa(1-m) - 2m}, \qquad \mathit{\Sigma}_2 - g(m) = m\ln\frac{\kappa(1-m)}{\kappa(1-m) - 2m} > 0. \tag{58}$$

The strict inequality holds for $0 < m < \kappa/(\kappa+2)$. At fixed $m$, the excess dissipation vanishes as $\kappa \to \infty$, when the memory can respond arbitrarily rapidly. At fixed $\kappa$, however, approaching the speed ceiling $m = \kappa/(\kappa+2)$ requires $k_- \to 0$. The chemical driving and the required power then diverge. To determine whether a different memory could maintain the same correlation at lower power, we next derive a bound that combines the thermodynamic and response-speed constraints.

### 4.3 Combined thermodynamic and kinetic bound

Eqs 32 and 45 are separate necessary conditions, but their consequences are not independent. The irreversible entropy production in eq 23 depends not only on the net probability current carried by a transition but also on how many forward and reverse transitions carry it. A given current carried by frequent forward and reverse transitions dissipates less than the same current carried by few transitions [11, 12]. The exit-rate cap limits how many forward transitions are available and therefore sets a minimum dissipation for each current.

To quantify this cost, consider a forward transition through channel $c$ and its reverse at fixed environmental state $z$, with frequencies

$$A = u(s,z)\,w(s,s' \mid o), \quad B = u(s',z)\,w(s',s \mid o). \tag{59}$$

Each frequency is the probability of occupying the initial joint state multiplied by the corresponding transition rate. We orient the pair so that its net probability current $J = A - B$ is nonnegative. This channel pair’s contribution to eq 23, expressed in units of $k_B$, is

$$(A - B)\ln\frac{A}{B} = A\,\psi\left(\frac{J}{A}\right), \qquad \psi(x) = -x\ln(1 - x), \quad 0 \le x < 1. \tag{60}$$

At fixed current $J > 0$ increasing $A$ also increases $B = A - J$, bringing their ratio closer to unity and reducing dissipation. Conversely, as $A$ approaches $J$, the reverse frequency vanishes and the entropy production diverges.

At each joint state $(s, z)$, stationarity determines the net current that system transitions must carry. If environmental transitions produce a net probability influx into this state, system transitions must remove it. To apply eq 43, consider all transition pairs whose net currents point outward from $(s, z)$. Their total outward current must be at least the required removal rate. It can be larger if other system transitions carry net current into the same state. Meanwhile, eq 42 limits the sum of their forward frequencies to

$$k_{\max} u(s, z) = k_{\max} p(s) \rho(z \mid s). \tag{61}$$

The convexity of $\psi$ allows the dissipation from these outgoing currents to be bounded using their total current and total forward frequency. The smallest possible contribution is obtained by using the full available exit capacity to carry only the current required by environmental influx. Summing over joint states and adding the maintenance term from eq 33 gives (**Supplemental Material**)

$$\frac{\dot{W}_{\text{chem}}}{k_B T} \ge \sum_s p(s)\, C\big(\rho(\cdot \mid s)\big), \qquad C(\rho) = D_Q(\rho) + k_{\max} \sum_z \rho(z)\, \psi\left(\frac{[(\rho Q)_z]_+}{k_{\max}\, \rho(z)}\right), \tag{62}$$

where $[x]_+ = \max(x, 0)$. The first term is the maintenance cost of Section 3. It compensates for the loss of correlation caused by environmental switching. The second is the additional dissipation required because the response is not arbitrarily fast. The argument of $\psi$ is the fraction of the available exit capacity needed to remove the environmental influx into the joint state. We call it the load. The response-speed condition, eq 45, requires the load not to exceed one, and eqs 60 and 62 show that the required power diverges as the load approaches one.

For small loads $\psi(x) = x^2 + O(x^3) \ge x^2$, thus eq 62 implies

$$\frac{\dot{W}_{\text{chem}}}{k_B T} - \sum_s p(s)\, D_Q\big(\rho(\cdot \mid s)\big) \ge \sum_s p(s) \sum_z \frac{[(\rho(\cdot \mid s) Q)_z]_+^2}{k_{\max} \rho(z \mid s)}, \tag{63}$$

At fixed conditional distributions, the leading finite-speed correction to the bound therefore decreases as $1/k_{\max}$. Like eqs 32 and 45, eq 62 applies regardless of what the system observes. This follows from stationarity, entropy production, and the exit-rate cap.

For the symmetric binary environment, write the conditional distribution as

$$\rho(y \mid s) = \frac{1 + y m_s}{2}, \qquad y = \pm 1. \tag{64}$$

Environmental switching drives this distribution toward equal probabilities. For $m_s \neq 0$, it therefore produces positive influx only into the less probable environmental state, $y = -\operatorname{sign}(m_s)$. The conditional influx there is $\gamma|m_s|$, while its conditional probability is $(1 - |m_s|)/2$. The corresponding load is

$$\frac{2|m_s|}{\kappa(1 - |m_s|)}, \qquad \kappa = \frac{k_{\max}}{\gamma}. \tag{65}$$

Substitution into eq 62 gives

$$\Sigma \geq \sum_s p(s)\, \Sigma_2(|m_s|; \kappa), \tag{66}$$

with $\Sigma_2$ given by eq 58. This inequality holds for every memory that obeys the exit-rate cap, whatever its number of states, and the two-state memory with $k_+ = k_{\max}$ satisfies it with equality. Eq 58 is therefore not only the power consumed by one device family: it is the minimum power at which any directly coupled memory can maintain the correlation $m$ against environmental switching at speed $\kappa$. For $m = 0.3$, for example, the minimum dimensionless power is 0.186 for unlimited speed, 0.213 for $\kappa = 10$, 0.287 for $\kappa = 3$, and 0.769 for $\kappa = 1$.

### 4.4 Predicting future environmental conditions

The correlations maintained by the memory also provide information about the future environment. This predictive information decreases with the prediction interval because environmental switching progressively erases knowledge of the present state. For the symmetric binary environment, the conditional mean of the future state is

$$\langle Y_{t+\tau} \mid Y_t = y \rangle = y e^{-2\gamma\tau}, \tag{67}$$

averaging this expression over the present conditional distribution $\rho(y \mid s)$ gives

$$\langle Y_{t+\tau} \mid S_t = s \rangle = a_\tau m_s, \qquad a_\tau = e^{-2\gamma\tau}. \tag{68}$$

Thus, knowing the present memory state $s$ gives the following probabilities for the future environmental state:

$$\Pr(Y_{t+\tau} = y \mid S_t = s) = \frac{1 + y\, a_\tau m_s}{2}. \tag{69}$$

Environmental switching therefore reduces each conditional bias by the same factor $a_\tau$. Since the stationary environmental probabilities are $1/2$, the mutual information between the present memory and the future environment is

$$G_\tau = \sum_s p(s) J[a_\tau m_s], \qquad J(x) = \frac{1 + x}{2} \ln(1 + x) + \frac{1 - x}{2} \ln(1 - x) \tag{70}$$

For the symmetric two-state memory, the conditional biases are $m_s = \pm m$, so that, $G_\tau = J(a_\tau m)$. In this case, eq 49 implies

$$G_\tau \leq J\left(a_\tau \frac{\kappa}{\kappa + 2}\right). \tag{71}$$

Finite response speed therefore limits predictive information as well as present accuracy. Environmental switching imposes a further reduction through $a_\tau$, lowering the predictive ceiling as the prediction interval increases.

The combined energetic and kinetic bound also determines the minimum power required to maintain prescribed predictive information. A memory with several states can distribute its correlations unevenly: some states may provide strong information about the environment, while others provide little. According to eqs 66 and 70, a state with correlation magnitude $m_s$ contributes $J[a_\tau m_s]$ to the average predictive information and requires a contribution of at least $\Sigma_2(|m_s|; \kappa)$ to the average dimensionless power.

As shown in the **Supplemental Material**, for fixed finite $\kappa$ and prediction interval $\tau$, $\Sigma_2(m; \kappa)$ is a convex function of $J(a_\tau m)$ over the admissible range of $m$. Physically, concentrating predictive information in a subset of strongly correlated memory states is therefore at least as costly as spreading the same positive information evenly with every state at a common correlation magnitude. Applying Jensen’s inequality to eqs 66 and 70 then gives

$$\Sigma \geq \Sigma_2(m^*; \kappa), \qquad J(a_\tau m^*) = G_\tau. \tag{72}$$

Here, $m^* \geq 0$ is the correlation magnitude that a symmetric two-state memory needs to provide the specified predictive information $G_\tau$.

The symmetric two-state memory with correlation $m^*$ and favored transition rate $k_+ = k_{\max}$ attains this bound. For a directly sensed binary environment, adding memory states therefore cannot reduce the minimum power required for a given predictive information. **Figure 3b** shows the resulting minimum-power curves. At each finite $\kappa$, the required power diverges as $G_\tau$ approaches the predictive ceiling $J[a_\tau \kappa/(\kappa + 2)]$, because the load then approaches one. In this case, reverse transitions must be suppressed entirely, which requires unbounded chemical driving.

## 5. A receptor-driven chemical memory

We now retain the same binary environment, $y = \pm 1$, but allow the memory to sense it only through receptor occupancy, $o = r$ as illustrated in **Figure 4**. The full external state is $z = (y, r)$, with $r = 0$ for an empty receptor and $r = 1$ for an occupied receptor. The binding rate depends on the environmental condition $a_y = a_0 e^{y\delta}$ whereas the unbinding rate $b$ is independent of $y$. The contrast $\delta$ measures receptor sensitivity. The ratio of binding rates in the two environmental states is $a_{+1}/a_{-1} = e^{2\delta}$. For $\delta = 0$, receptor dynamics is independent of the environmental condition and therefore provides no information about it.

The memory has two states $s = 0,1$, and receptor occupancy controls which chemical transition channel is active. An occupied receptor opens a channel favoring $0 \to 1$, while an empty receptor opens a different channel favoring $1 \to 0$. Thus, the favored transitions drive the memory toward agreement with the receptor state. Each active channel permits transitions in both directions, with favored rate $k_+$ and reverse rate $k_- = k_+ e^{-F}$. The resulting memory transition rates are

$$
\begin{aligned}
w(0,1 \mid r = 1) = k_+, \quad & w(1,0 \mid r = 1) = k_-, \\
w(1,0 \mid r = 0) = k_+, \quad & w(0,1 \mid r = 0) = k_-.
\end{aligned}
\tag{73}
$$

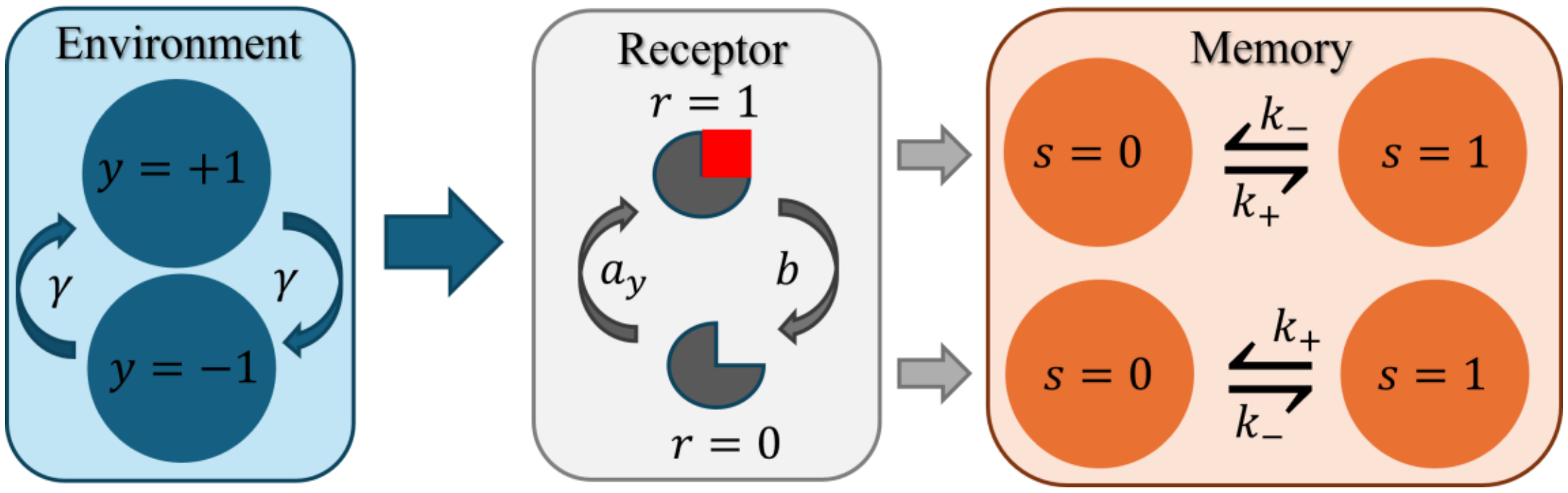

**Figure 4. Receptor-mediated sensing of a binary environment.** The environment switches between two states $y = \pm 1$ with rate $\gamma$. The receptor binds with environment dependent rate $a_y$ and unbinds with rate $b$, producing the occupancy states $r = 1$ or $r = 0$. The memory responds to the receptor occupancy and has two states $s = 0$ and $s = 1$. For an occupied receptor, transition favors $s = 1$, whereas for an empty receptor it favors $s = 0$, with forward and reverse rates $k_+$ and $k_-$, respectively.

The two memory states have equal energies, and each favored transition consumes chemical work $\Delta\mu = k_B T F$. Consequently, the forward-to-reverse rate ratio is $e^F$, as required by local detailed balance. In the rate representation introduced in Section 2, each channel has prefactor $\sqrt{k_+ k_-}$ when open and zero when closed. Receptor occupancy therefore selects the active channel, while chemical driving determines its directional bias.

This construction satisfies the coupling and energetic assumptions of Section 2. In particular, the memory transition rates depend on $r$ alone: the same receptor occupancy produces the same rates under either environmental condition. Information about $y$ reaches the memory only through the receptor’s binding and unbinding dynamics.

## 5.1 Stationary probabilities, dissipation, and what is being predicted

The joint process has eight states $(s, y, r)$, corresponding to the two memory states, two environmental conditions, and two receptor occupancy states. The external dynamics consists of environmental switching, receptor binding, and receptor unbinding, with rates

$$Q\big((y,r),(-y,r)\big) = \gamma, \qquad Q\big((y,0),(y,1)\big) = a_y, \qquad Q\big((y,1),(y,0)\big) = b. \tag{74}$$

All other off-diagonal external rates vanish, and each diagonal entry is minus the total external exit rate from that state. Environmental switching leaves receptor occupancy unchanged, while binding and unbinding leave the environmental condition unchanged. Memory transitions change only $s$, with flip rate $k_+$ when $s \neq r$ and $k_-$ when $s = r$.

Substituting these rates into the stationary balance equation, eq 43, gives eight linear equations for $u\big(s,(y,r)\big)$. Each equation balances the probability entering and leaving a joint state through environmental switching, receptor transitions, and memory flips. Together with normalization,

$$\sum_{s,y,r} u\big(s,(y,r)\big) = 1, \tag{75}$$

these equations determine the stationary joint distribution. The memory-state probabilities and conditional external distributions then follow from eqs 6 and 7:

$$p(s) = \sum_{y,r} u\big(s,(y,r)\big), \qquad \rho(y,r \mid s) = \frac{u\big(s,(y,r)\big)}{p(s)}. \tag{76}$$

The entropy flow generated by memory transitions follows directly from the same probabilities. At fixed $(y,r)$, a favored transition starts from the mismatched state $s = 1 - r$, occurs with frequency $k_+ u\big(1-r,(y,r)\big)$, and transfers entropy $k_B F$ to the environment. The reverse transition starts from the matched state $s = r$, occurs with frequency $k_- u\big(r,(y,r)\big)$, and transfers entropy $-k_B F$. Eq 14 therefore reduces to

$$\Sigma \equiv \frac{\dot{S}_{\text{env}}}{k_B \gamma} = \frac{F}{\gamma} \sum_{y,r} \left[ k_+ u\big(1-r,(y,r)\big) - k_- u\big(r,(y,r)\big) \right]. \tag{77}$$

Thus, the dimensionless dissipation is the chemical driving multiplied by the net frequency of favored memory transitions, measured relative to the environmental switching rate.

The same stationary probabilities also give the information decay rate $\ell$ through eqs 30 and 31. The rate $\ell$ measures the loss of correlations between the memory and the full external state $Z = (Y,R)$, whose dynamics is described by $Q$. It therefore includes correlation loss caused by receptor binding and unbinding as well as by environmental switching. At steady state, memory transitions must replenish these correlations.

The predictive gain considered below instead measures information about the future environmental condition $Y$. To evaluate it, we first sum over receptor occupancy,

$$\rho(y \mid s) = \sum_{r} \rho(y,r \mid s), \tag{78}$$

and then propagate the environmental state forward in time. A memory can therefore expend chemical power tracking receptor fluctuations even when those fluctuations provide little or no information about $Y$. In particular, at $\delta = 0$, receptor dynamics is independent of the environmental condition: correlations between the memory and receptor can remain nonzero, while predictive information about $Y$ vanishes.

Using the conditional distribution $\rho(y \mid s)$ obtained above, we calculate the environmental bias associated with each memory state,

$$m_s = \sum_{y} y \, \rho(y \mid s) = \sum_{y,r} y \, \rho(y, r \mid s). \tag{79}$$

Eq 70 then gives the predictive information $G_\tau$.

**Table 1** compares $G_\tau$ with the chemical power $\Sigma$ and the information maintenance rate $\ell/\gamma$ for $a_0/\gamma = b/\gamma = 2$, $\gamma\tau = 0.35$, $F = 2$, and $k_+ = k_{\max}$. Every row satisfies $\Sigma \geq \ell/\gamma$. Substituting the stationary distributions $\rho(y, r \mid s)$ into the combined bound, eq 62, gives equality in every row. For these parameter sets, the net memory current at each fixed external state $(y, r)$ flows from the mismatched state $s = 1 - r$ to the matched state $s = r$, through a single active channel with favored rate $k_{\max}$. The device therefore uses the full available exit capacity to remove the environmental influx into each mismatched state, attaining the bound for its stationary distribution.

**Table 1:** Receptor-driven memory at $F = 2$.

| Contrast $\delta$ | Speed $\kappa$ | Gain $G_\tau$ (nats)[a)] | Power $\Sigma$ | Decay $\ell/\gamma$[b)] |
| ---: | ---: | ---: | ---: | ---: |
| 0 | 3 | 0.00000 | 1.40102 | 0.51240 |
| 1 | 1 | 0.00089 | 0.64772 | 0.12056 |
| 1 | 3 | 0.00271 | 1.33868 | 0.49486 |
| 1 | 10 | 0.00493 | 2.22392 | 1.36022 |

[a)] The gain corresponds to the future environmental condition $Y$; [b)] the decay rate describes correlations with the full external state $(Y, R)$.

The excess power $\Sigma - \ell/\gamma$ is consequently equal to the finite-response contribution in eq 62, divided by $\gamma$. This contribution accounts for approximately $39\% - 81\%$ of the total power in **Table 1**. The row at $\delta = 0$ also illustrates the distinction discussed above: power consumption and information maintenance remain positive, while predictive information about the environmental condition is exactly zero.

At zero contrast, receptor dynamics is independent of the environmental condition. The stationary distribution therefore factorizes as $u(s, (y, r)) = \mu(s, r)/2$, so $\rho(y \mid s) = 1/2$, $m_s = 0$ and $G_\tau = 0$. In other words, chemical expenditure maintains a record of receptor fluctuations, but those fluctuations carry no information about the environmental condition.

Equality in eq 62 establishes the minimum power required to maintain each stationary distribution generated by the device. It does not imply that the device maximizes predictive information at the same power and response-rate allowance. We examine this optimization next.

## 5.2 Separating response speed and chemical power

At nonzero contrast, increasing the memory update rate at fixed chemical driving $F$ increases both predictive information and power consumption in the examples considered here. **Figure 5a** shows how this behavior depends on receptor sensitivity. For comparison, the figure also shows the information that the current receptor state provides about the future environmental condition. In any case shown, the two-state memory remains below this curve with its state following receptor occupancy with a delay and errors. The current receptor state is nevertheless not an upper limit for receptor-driven memories. In general, the complete receptor history contains at least as much predictive information and a memory with more internal states can retain part of the difference (**Section 6.2**).

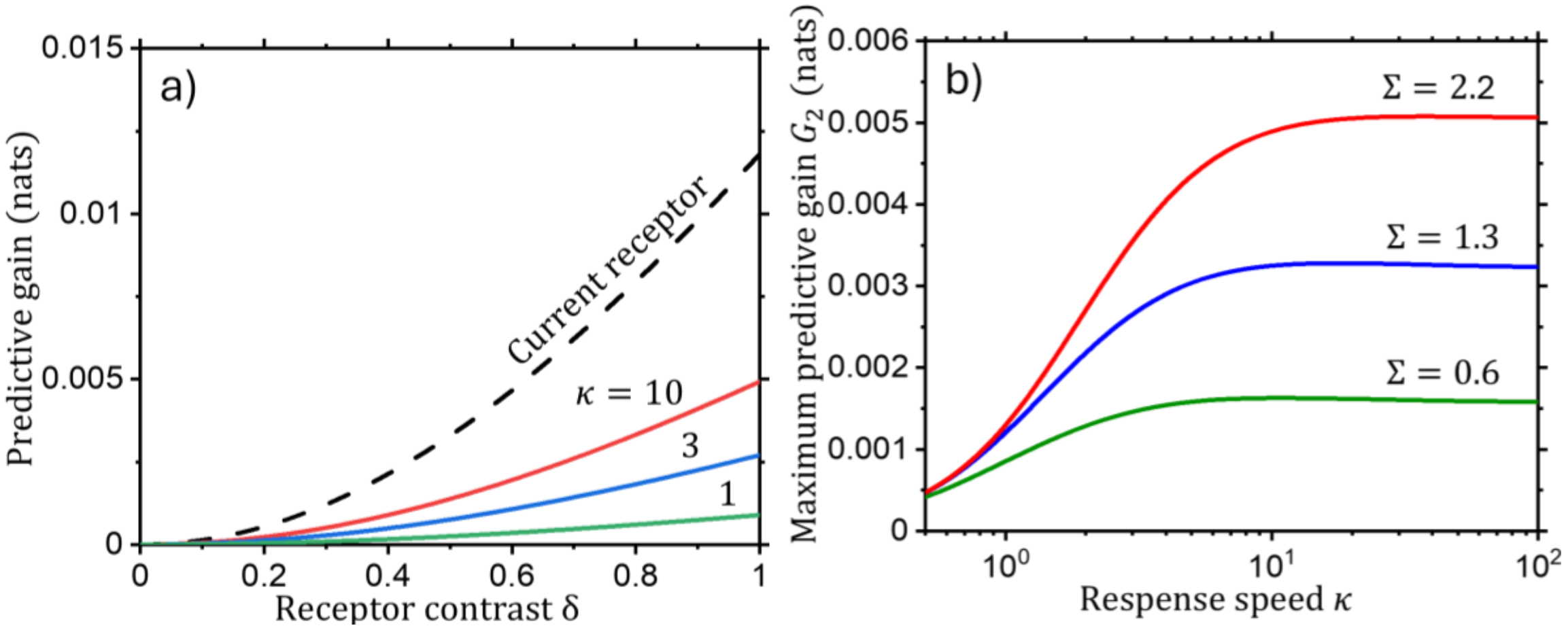

**Figure 5.** Stationary receptor-driven memory calculated from eqs 43, 70, and 77, with $a_0/\gamma = b/\gamma = 2$ and $\gamma\tau = 0.35$. **(a)** Predictive gain at $F = 2$ for three response speeds. The dashed curve gives predictive information in the current receptor state. **(b)** Maximum predictive gain $G_2$ at $\delta = 1$ under fixed dimensionless chemical power allowance, obtained by optimizing $k_+ \leq k_{\max}$ and $F$.

We now ask a different question: for a given chemical-power allowance and response-rate cap, what is the largest predictive information attainable within the two-state receptor-driven architecture of eq 73?

For fixed receptor dynamics, prediction interval, power allowance $\Sigma_0$, and rate $\kappa$, define

$$G_2(\Sigma_0, \kappa; \delta, \tau) = \max_{0 \leq k_+ \leq k_{\max}; F \geq 0; \Sigma(k_+, F) \leq \Sigma_0} G_\tau(k_+, F) \tag{80}$$

For each pair $(k_+,F)$, the stationary distribution is obtained from eqs 43 and 74-76, and the power and predictive information follow from eqs 77 and 70. The optimization is two-dimensional and introduces no additional physical assumptions.

This optimization differs from operating the device at $k_+ = k_{\max}$. At fixed power, increasing $k_+$ requires weaker chemical driving $F$, which increases the relative reverse rate $e^{-F}$. Consequently, the gain obtained by forcing $k_+ = k_{\max}$ can exhibit a shallow maximum and subsequently decrease as the rate allowance increases. This decrease is not a fundamental speed–prediction tradeoff. Once $k_+$ is optimized subject to $k_+ \leq k_{\max}$, enlarging the rate allowance cannot reduce the maximum gain, because all operating points available at the smaller rate allowance remain available at the larger one.

**Figure 5b** shows the numerically optimized quantity $G_2$ calculated at $\delta = 1$, $a_0/\gamma = b/\gamma = 2$ and $\gamma\tau = 0.35$. It first improves rapidly with $\kappa$. At sufficiently large $\kappa$, the optimum can occur below the rate cap, after which further increases in $k_{\max}$ produce no benefit within this architecture. For example, at $\Sigma_0 = 0.6$, numerical optimization gives $G_2 = 0.00041$ nats at $\kappa = 0.5$, while the large-rate optimum is approximately $0.00163$ nats and occurs at $k_+/\gamma \approx 10.8$. Thus, finite response speed is the principal limitation when the memory is slow, whereas at larger rate allowance the fixed power budget and the architecture of the two-state readout become limiting.

The optimization is deliberately restricted to the two-state device of eq 73. It therefore gives an achievable value within this architecture, rather than a universal optimum over all receptor-driven memories. Additional internal states can in principle retain more of the receptor history and need not obey the same two-parameter structure. The resulting $G_2$ can be compared with the observation-blind energetic and kinetic limits and with the receptor-history limit.

## 6. Thermodynamic and kinetic conditions are not sufficient

The thermodynamic and kinetic conditions derived above are necessary but do not determine whether the memory can acquire the information required to establish a prescribed correlation. We therefore construct a target correlation that satisfies these conditions yet cannot be maintained by any memory driven solely by receptor occupancy. Unlike the zero-contrast example of Section 5, this limitation persists when the receptor itself carries information about the environmental condition.

### 6.1 A target that passes the energy and speed tests

For the target construction, we label the two equally probable memory states $s = \pm 1$. Each state is intended to identify the corresponding environmental condition $y = s$ with probability $(1 + \varepsilon)/2$. We prescribe the conditional distribution

$$p(s) = \frac{1}{2}, \qquad \rho_{\text{target}}(y, r \mid s) = \pi(y, r)(1 + s\varepsilon y), \qquad 0 < \varepsilon < 1. \tag{81}$$

where $\pi(y,r)$ is the stationary distribution of the external environment–receptor process. The factor $1 + s\varepsilon y$ increases the probability of environmental states matching the memory and decreases the probability of those opposing it.

Because the two environmental conditions are equally probable,

$$\sum_{r} \pi(y,r) = \frac{1}{2}. \tag{82}$$

Summing eq 81 over receptor occupancy therefore gives

$$\rho_{\text{target}}(y \mid s) = \frac{1 + s\varepsilon y}{2}. \tag{83}$$

Thus, the conditional bias is $m_s = s\varepsilon$, and the memory identifies the environmental condition correctly with the prescribed probability $(1 + \varepsilon)/2$.

The target is a consistent probability distribution. It is nonnegative for $0 < \varepsilon < 1$, and each conditional distribution sums to unity. Moreover, averaging over the two equally probable memory states gives

$$\sum_{s=\pm 1} p(s)\rho_{\text{target}}(y,r \mid s) = \frac{\pi(y,r)}{2}[(1 + \varepsilon y) + (1 - \varepsilon y)] = \pi(y,r). \tag{84}$$

Together with eq 81 it specifies the correlation we wish to maintain. Whether a memory observing only receptor occupancy can realize it is the question examined below.

Applying the external generator in eq 74 to the target distribution gives

$$\left[\rho_{\text{target}}(\cdot \mid s)Q\right](y,r) = -2\gamma s\varepsilon y\, \pi(-y,r). \tag{85}$$

To obtain this result, we use the stationarity of the external distribution, $\pi Q = 0$. Receptor binding and unbinding leave $y$ unchanged and therefore preserve the weighting factor $1 + s\varepsilon y$ in eq 81. Environmental switching changes its sign-dependent part, producing eq 85. Thus, external dynamics removes probability from states in which the memory agrees with the environment, $sy = 1$, and supplies probability to states in which they disagree, $sy = -1$. Memory transitions must compensate for this redistribution to maintain the target correlation.

The probability ratio entering eq 28 is $\rho_{\text{target}}(y,r \mid s)/\pi(y,r)$, so

$$\frac{\ell_{\text{target}}}{\gamma} = \varepsilon \ln \frac{1 + \varepsilon}{1 - \varepsilon} = g(\varepsilon), \qquad G_{\text{target}} = J(a_\tau \varepsilon). \tag{86}$$

The thermodynamic test therefore assigns the finite necessary power $k_B T \gamma g(\varepsilon)$. The combined bound, eq 62, adds a finite-response cost. This additional cost remains finite provided the required probability removal does not exhaust the available exit capacity.

To check this requirement, consider the positive components of eq 85, which occur when $sy = -1$. At these states, the environmental influx is $2\gamma\varepsilon\pi(-y,r)$, while the target conditional probability is $(1-\varepsilon)\pi(y,r)$. The response-speed condition therefore becomes

$$\frac{2\varepsilon}{1-\varepsilon}\frac{\pi(-y,r)}{\pi(y,r)} \leq \kappa. \tag{87}$$

For an insensitive receptor, $\pi(-y,r) = \pi(y,r)$, and this condition reduces to $2\varepsilon/(1-\varepsilon) \leq \kappa$.

Any positive rate allowance thus permits sufficiently small positive target correlations. Their thermodynamic maintenance cost also becomes arbitrarily small, since $g(\varepsilon) = 2\varepsilon^2 + O(\varepsilon^4)$. At fixed $\kappa > 0$, the finite-response contribution in eq 58 is likewise of order $\varepsilon^2$, with leading term $2\varepsilon^2/\kappa$ in dimensionless units. Consequently, for any positive power and rate allowances, a sufficiently small $\varepsilon > 0$ satisfies the combined bound as well as the separate energetic and kinetic conditions.

Nevertheless, an insensitive receptor supplies no information about $Y$. Under the causal operation assumptions of **Section 2**, no memory driven solely by that receptor can establish the nonzero environmental correlation prescribed by eq 81. The target therefore passes the separate maintenance-power and response-speed tests as well as the combined bound, while remaining physically unattainable. This example demonstrates that sufficient power and response speed do not guarantee access to the information required to maintain a correlation.

For a two-state memory, we can test the target directly against the stationarity condition, eq 43. Let $\omega_r$ denote the transition rate from $s = -1$ to $s = +1$ and $\eta_r$ is the reverse rate when the receptor occupancy is $r$. Because the memory observes only receptor occupancy, these rates must be the same for both environmental conditions $y = \pm 1$.

For the joint state $(s = +1, y, r)$, memory transitions supply probability at rate $\omega_r\, u\big(-1,(y,r)\big)$ and remove it at rate $\eta_r\, u(+1,(y,r))$. Their net contribution must balance the external probability flow in eq 85. Substituting the target probabilities from eq 81 gives

$$\frac{\pi(y,r)}{2}\left[(1-\varepsilon y)\,\omega_r - (1+\varepsilon y)\,\eta_r\right] = \gamma\varepsilon y\,\pi(-y,r). \tag{88}$$

For $y = +1$ the right side is positive, which requires $\omega_r > \eta_r$. Physically, memory transitions must favor $s = +1$ to replenish the probability removed by environmental switching. For $y = -1$ it is negative, which requires $\omega_r < \eta_r$. Memory transitions must now favor $s = -1$.

These incompatible requirements apply to the same receptor occupancy $r$, and therefore to the same pair of rates. No nonnegative $\omega_r$ and $\eta_r$ can satisfy both, irrespective of receptor contrast. The target requires the memory to favor opposite transitions under the same observed receptor state, depending on an environmental condition it cannot directly observe.

This argument rules out the particular two-state target in eq 81. A stronger test follows from the information contained in complete receptor history.

## 6.2 Failure of sensory accessibility for an informative receptor

We now consider nonzero receptor contrast, for which receptor dynamics carries information about environmental condition. A binding event favors the condition with the larger binding rate, whereas a long interval during which the receptor remains empty favors the condition with the smaller rate. Thus, information is encoded in both receptor transitions and their timing.

The complete receptor history contains all binding and unbinding events and the intervals between them. A causal memory driven solely by receptor occupancy can process and retain this information, but its independent internal fluctuations cannot provide additional information about the environment [16, 20, 29]**.** Its predictive gain must therefore satisfy

$$G_{\tau} \leq G_{\text{hist}}, \tag{89}$$

where $G_{\text{hist}}$ is the mutual information between the complete receptor history up to time $t$ and the future environmental condition $Y_{t+\tau}$. This bound applies regardless of the memory’s number of states, response speed, or chemical power.

The **Supplementary Material** derives an analytical upper bound $U_2(\delta)$ on $G_{\text{hist}}$ by balancing the information supplied by receptor observations against its loss through environmental switching. This bound explicitly accounts for how environmental information reaches the memory and therefore provides a sensory-accessibility condition distinct from the thermodynamic maintenance bound in eq 32. Thus, $G_2$ provides an achievable benchmark for the two-state memory, while $U_2$ bounds the predictive information available from the complete receptor history. A target above $U_2$ is inaccessible to every memory driven solely by that receptor. Comparing these quantities with the target predictive information distinguishes limitations of the memory architecture from those imposed by sensor access.

To illustrate these limitations, consider $a_0/\gamma = b/\gamma = 2$, $\kappa = 3$, $\varepsilon = 0.3$, and $\gamma\tau = 0.35$. The target memory identifies the present condition correctly with probability 0.65. From eq 86, its information-maintenance rate and predictive gain are

$$\frac{\ell_{\text{target}}}{\gamma} = 0.18571, \qquad G_{\text{target}} = 0.01114 \text{ nats}. \tag{90}$$

Both quantities are fixed by the prescribed correlation strength and prediction interval and are therefore independent of the receptor sensitivity $\delta$ .

We first check whether the available response rate can support the target. For $a_{\pm} = a_0 exp(\pm\delta)$, **Supplemental Material** shows that the stationary ratio in eq 87 is at most $exp(2\delta)$. Hence the sufficient speed condition

$$\frac{2\varepsilon}{1-\varepsilon}exp(2\delta) \leq \kappa \tag{91}$$

holds throughout $0 \leq \delta \leq 0.55$ for this example. Even at the upper end of this interval, its left-hand side is approximately $2.575$, below the available rate ratio $\kappa = 3$.

The target also passes the combined energetic and kinetic test. For the prescribed target distribution, the dimensionless lower bound in eq 62 is

$$\Sigma_{\text{bound}} = \frac{1}{\gamma}\sum_{s} p(s)C\left(\rho_{\text{target}}(\cdot|\, s)\right). \tag{92}$$

Evaluating this expression with the exact receptor probabilities (**Supplemental Material**) gives a required power $\Sigma_{\text{bound}} = 0.2867$ at $\delta = 0$, equal to $\Sigma_2(0.3; 3)$, and an outward-rounded cellwise evaluation shows $\Sigma_{\text{bound}} < 0.30682$ throughout $0 \leq \delta \leq 0.55$. Thus, this necessary lower bound remains below the available power allowance $\Sigma_0 = 0.31$, compared with $g(\varepsilon) = 0.1857$ from the maintenance test alone. Passing this test does not establish that a receptor-driven memory can realize the target.

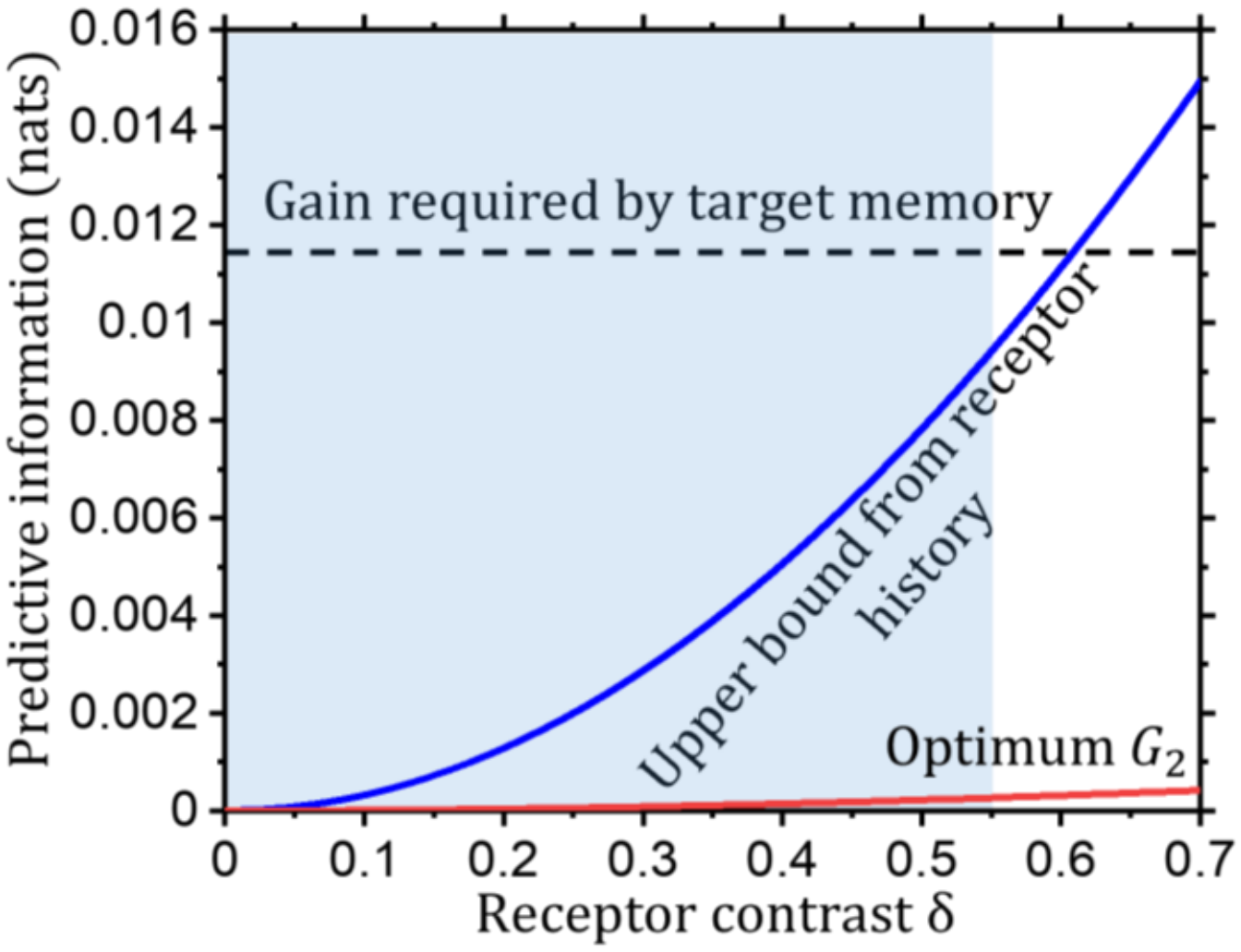

**Figure 6** Sensory-accessibility test for the target correlation. The dashed line is the target predictive gain from eq 86 with $\varepsilon = 0.3$. The solid curve is the analytical upper bound $U_2(\delta)$ on predictive information available from the complete receptor history. The lower curve shows $G_2$, the maximum predictive gain of two-state memory. Throughout the shaded interval the target passes the combined energetic and speed test, eq 62, but exceeds the available sensory information. Parameters used in calculations are $a_0/\gamma = b/\gamma = 2, \gamma\tau = 0.35, \Sigma_0 = 0.31$ and $\kappa = 3$.

Throughout the same interval, however, even the complete receptor history provides insufficient predictive information to support the target. At $\delta = 0.30$, the analytical history bound $U_2$ on $G_{\text{hist}}$ is about 0.00287 nats, far below the target requirement of 0.01114 nats. A numerical evaluation over subintervals, with rounding chosen to preserve the upper bound (**Supplemental Material**), establishes $G_{\text{hist}} < 0.00951$ throughout the full interval $0 \leq \delta \leq 0.55$. Since every memory driven solely by receptor occupancy satisfies $G_\tau \leq G_{\text{hist}}$, none can attain the target predictive information anywhere in this interval. Thus, the target passes the maintenance-power, response-speed, and combined tests, yet requires more information than the receptor’s complete observation history supplies (**Figure 6**).

The optimized two-state memory provides a complementary achievable value such that for $\delta = 0.30$, $\Sigma_0 = 0.31$, $\kappa = 3$, numerical optimization gives $G_2 = 8.09 \times 10^{-5}$ nats, with $\kappa = 3$ and $F \approx 0.792$. At this point,

$$8.09 \times 10^{-5} = G_2 \leq G_{\text{hist}} \leq 2.87 \times 10^{-3} < 1.11 \times 10^{-2} = G_{\text{target}}.$$

Because the target predictive gain exceeds the receptor history bound, no causal receptor driven memory can attain it. The gap between $G_2$ and this bound limits possible improvement from more complex memory architectures.

Increasing the power available to the memory cannot overcome this information deficit, because it does not change receptor dynamics or the information contained in the receptor history. The limitation also extends beyond the numerical example above. At weak contrast, the upper bound on $G_{\text{hist}}$ vanishes as $\delta^2$, whereas a target with fixed $\varepsilon > 0$ requires the nonzero predictive gain $J(a_\tau \varepsilon)$ at any finite prediction interval $\tau$.

If the target satisfies the response-speed condition and the combined power bound with strict margins at $\delta = 0$, continuity ensures that both remain satisfied over a finite interval of positive contrast. For sufficiently small $\delta > 0$, however, the receptor-history bound remains below the target predictive gain. Thus, even a receptor that carries environmental information can supply too little of it to establish a correlation that passes both the energetic and kinetic tests.

## 7. Discussion and conclusions

The results separate three questions that are often conflated. First, how much power is required to maintain a proposed stationary correlation against environmental decorrelation? Second, can probability be moved rapidly enough to support that correlation? Third, does the observation channel supply the environmental information required to establish that correlation? These questions generate distinct necessary conditions rather than interchangeable bounds. The first two combine into a single, stricter condition. This combined thermodynamic and kinetic condition is observation-blind: it constrains the probability currents and dissipation required to maintain a prescribed stationary distribution, but does not determine whether that distribution can actually be generated through the available observation channel. For a fixed observation channel, the third imposes an additional restriction that cannot be removed by increasing the downstream power or response speed.

The maintenance inequality in eq 32 follows from the established thermodynamics of continuous information flow [3, 4], with the information decay rate measuring how rapidly environmental changes make the stored record outdated [21]. The finite-response condition in eq 45 adds a restriction on the probability flow required to sustain each stationary conditional distribution. Environmental transitions impose a net influx into certain joint states, and memory transitions must remove this influx without exceeding the available exit rate. This gives a stationary accuracy ceiling that persists even with arbitrarily strong chemical driving. The ceiling itself follows directly from stationary probability balance and the exit-rate cap, but its form makes it independent of the number of memory states and gives the finite-speed divergence in the combined bound a direct physical meaning.

The combined power bound in eq 62 follows from the relation between probability currents, transition activity, and dissipation [9, 11, 12, 30, 31]. For a directly observed symmetric binary environment, a two-state chemical memory attains this bound, and convexity shows that additional memory states cannot reduce the minimum power at fixed predictive information. Exact saturation is also demonstrated for the specific receptor-driven examples of Section 5. Whether the bound is sharp for more general environments and observation structures remains open.

The sensory restriction connects the present results to earlier studies of information stored in receptor histories [16, 20], prediction by biochemical networks [24, 25], and information harvesting through partially observed signals [26, 27]. In particular, recent work has examined how transduction can be adjusted to balance information acquisition and dissipation when the underlying environmental process is hidden. The present study addresses the realizability of a prescribed stationary correlation for a fixed observation channel. The complete receptor history sets an upper bound on the predictive information available to any causal downstream memory, regardless of its number of states or chemical power supply.

We assume a finite-state Markov environment, a finite-state system in a unique steady state after preparation has been forgotten, autonomous environmental dynamics, and causal environmental access through an observation variable. The thermodynamic model further assumes rate-controlled coupling, in which observations modify channel prefactors but not system energies or chemical affinities. Continuous-state systems, non-Markov environments, energy-modulating observation mechanisms, and externally controlled protocols may require different realizability conditions. In addition, the chemical power considered here includes only dissipation associated with system transitions and therefore does not represent the total energetic cost of a complete sensing device.

Within these assumptions, a stationary correlation can be energetically affordable and kinetically feasible yet still be physically unattainable because the available observation channel cannot supply the required information. Determining the best attainable memory therefore requires transition rates that satisfy thermodynamic, kinetic, and sensory constraints simultaneously.

# Supplemental Material for

# Thermodynamic, kinetic and sensory constraints on stationary correlations in physical memory

Andrey V. Dobrynin* [1)] and Anastasia Stroujkova[2)]

[1)] *Department of Chemistry, University of North Carolina, Chapel Hill, NC, 27599, United States*

[2)]*SeisLogic, LLC, Chapel Hill, NC, 27599, United States*

e-mail: avd@email.unc.edu

## S1 Combined power bound and convexity

### S1.1 Derivation of eq 62.

Group the terms of eq 14 by pairs of opposite transitions. For a channel joining $s$ and $s'$ at environmental state $z$, with forward and reverse frequencies $A$ and $B$, eq 12 gives $w_c(s, s' \mid o)/w_{\bar{c}}(s', s \mid o) = (A/B)[u(s', z)/u(s, z)]$. Therefore

$$\frac{\dot{S}_{\text{env}}}{k_B} = \sum_{\text{pairs}} (A - B) \ln \frac{A}{B} + \sum_{\text{pairs}} (A - B) \ln \frac{u(s', z)}{u(s, z)}. \tag{S1.1}$$

The first sum is the irreversible entropy production of eq 23, divided by $k_B$. The second sum collects the net system probability flow into each joint state, weighted by $\ln u(s, z)$. By eq 43 that net flow equals $-[u(s, \cdot)Q](z)$. Writing $u(s, z) = p(s)\rho(z \mid s)$ and using $\pi Q = 0$ turns the second sum into $\ell$, recovering eq 33.

Parallel channels joining the same two states can be merged. The function $(A - B) \ln(A/B)$ is homogeneous of degree one and jointly convex in $(A, B)$, so by the log-sum inequality the sum over parallel channels is no smaller than the same function of their combined frequencies.

Orient each pair so that $J = A - B \geq 0$ and write its contribution as $A\,\psi(J/A)$, eq 60. The function $\psi$ is increasing and convex for $0 \leq x < 1$, and

$$\frac{\partial}{\partial A} \left[ A\,\psi \left( \frac{J}{A} \right) \right] = -\frac{x^2}{1 - x} \leq 0, \qquad x = \frac{J}{A}. \tag{S1.2}$$

Assign each pair to the joint state from which its net current leaves. Because $A\,\psi(J/A)$ is homogeneous and convex, all pairs assigned to one joint state $(s, z)$ together contribute at least $A_{\text{out}}\psi(J_{\text{out}}/A_{\text{out}})$, where $A_{\text{out}}$ and $J_{\text{out}}$ are their total forward frequency and total net current. The exit-rate cap, eq 42, gives $A_{\text{out}} \leq k_{\text{max}}u(s, z)$, and by eq S1.2 replacing $A_{\text{out}}$ with this upper limit can only lower the estimate. Stationarity, eq 43, gives $J_{\text{out}} \geq \left[[u(s, \cdot)Q](z)\right]_+$, and $\psi$ is increasing. Hence

$$\sum_{\text{pairs}} (A - B) \ln \frac{A}{B} \geq \sum_{s,z} k_{\text{max}}\, u(s, z)\, \psi \left( \frac{\left[[u(s, \cdot)Q](z)\right]_+}{k_{\text{max}}\, u(s, z)} \right). \tag{S1.3}$$

Writing $u(s,z) = p(s)\rho(z \mid s)$ and adding $\ell$ gives eq 62. No property of the observation variable was used. Sufficient conditions for equality are that at each joint state the net current either only leaves or only enters, and that the leaving current be carried by a single pair whose forward rate equal $k_{\max}$. The directly coupled two-state memory in **Section 4** with $k_+ = k_{\max}$ and the receptor-driven examples in **Table 1** of **Section 5** satisfy these conditions.

## S1.2 Binary environment

For $\rho(y \mid s) = (1 + ym_s)/2$, the environmental term is $[\rho(\cdot \mid s)Q](\mathrm{y}) = -\gamma y m_s$. It is positive only at $y = -\mathrm{sign}(m_s)$ for $m_s \neq 0$, where it equals $\gamma|m_s|$ and $\rho(y \mid s) = (1 - |m_s|)/2$. Hence

$$\frac{\left[(\rho(\cdot \mid s)Q)_y\right]_+}{k_{\max}\,\rho(y \mid s)} = \frac{2|m_s|}{\kappa(1 - |m_s|)},$$

$$\frac{C\left(\rho(\cdot \mid s)\right)}{\gamma} = g(|m_s|) + |m_s|\ln\frac{\kappa(1 - |m_s|)}{\kappa(1 - |m_s|) - 2|m_s|} = \Sigma_2(|m_s|; \kappa), \tag{S1.4}$$

Here $\kappa = k_{\max}/\gamma$, $g$ is defined in eq 55 and $\Sigma_2$ is given by eq 58. The load agrees with eq 65. Averaging the second relation over $s$ gives eq 66. At $m_s = 0$, cost vanishes by continuity.

## S1.3 Convexity of the minimum-power curve

Let $G(m) = J(a_\tau m)$ and $F(x) = \Sigma_2(G^{-1}(x); \kappa)$ for $0 \leq x < G\left(\kappa/(\kappa + 2)\right)$. Equations 66 and 70 give

$$\Sigma \geq \sum_s p(\mathrm{s})\, F\left(G(|m_s|)\right), \qquad \sum_s p(\mathrm{s})\, G(|m_s|) = G_\tau \tag{S1.5}$$

because $J$ is even. Jensen's inequality therefore yields eq 72 if $F$ is convex, that is, if $F'(x) = \Sigma_2{}'(m; \kappa)/G'(m)$ increases with $m$. With $c = 1 + 2/\kappa$,

$$\Sigma_2(m; \kappa) = m \ln\frac{1 + m}{1 - cm}, \qquad G'(m) = a_\tau\, \mathrm{artanh}(a_\tau m). \tag{S1.6}$$

Both functions have power series with nonnegative coefficients for $0 \leq m < 1/c$:

$$\Sigma_2{}'(m; \kappa) = \sum_{n \geq 1} \frac{n + 1}{n}\left[c^n + (-1)^{n+1}\right]m^n, \qquad G'(m) = \sum_{j \geq 0} \frac{a_\tau^{2j+2}}{2j + 1}\, m^{2j+1}. \tag{S1.7}$$

The series for $\Sigma_2{}'$ contains odd and even powers of $m$, whereas $G'$ contains only odd powers. We therefore compare the two parts separately. For the odd powers ($n = 2j + 1$) and for the even powers divided by $m$ ($n = 2j + 2$), the ratios of coefficients to those of $G'$ are

$$r_j^{\mathrm{odd}} = \frac{(2j + 2)\left(c^{2j+1} + 1\right)}{a_\tau^{2j+2}}, \qquad r_j^{\mathrm{even}} = \frac{(2j + 1)(2j + 3)\left(c^{2j+2} - 1\right)}{(2j + 2)\, a_\tau^{2j+2}}. \tag{S1.8}$$

Both are nondecreasing in $j$ for $c \geq 1$ and $0 < a_\tau \leq 1$. After a common factor $m$ is removed, each pair of series is a power series in $m^2$ with positive denominator coefficients, and nondecreasing coefficient ratios then imply a nondecreasing ratio of the series [32]. The odd part of $\Sigma_2{}'/G'$ is therefore nondecreasing, and the even part, being $m$ times a nonnegative nondecreasing function, is nondecreasing as well. Hence $F$ is convex at every finite $\kappa$, and Eq. (72) follows for memories with any number of states. The limit $\kappa \to \infty$ follows by continuity.

## S2 Receptor calculations supporting the examples

### S2.1 Stationary receptor probabilities and the speed test

Conditioned on an environmental trajectory, the receptor occupancy probability $\eta(t)$ obeys

$$\dot{\eta} = a(t)(1 - \eta) - b\eta, \qquad for\ \ a_- \le a(t) \le a_+ \tag{S2.1}$$

The interval with endpoints $\eta_- = a_-/(a_- + b)$ and $\eta_+ = a_+/(a_+ + b)$ is invariant and attracting. The derivative is nonnegative at the lower endpoint and nonpositive at the upper one. After the initial preparation is forgotten, averaging over trajectories ending in either environmental condition gives

$$\eta_- \le P(R = 1 \mid Y = y) \le \eta_+. \tag{S2.2}$$

The environmental marginal is symmetric. Consequently,

$$\frac{\pi(-y, 1)}{\pi(y, 1)} \le \frac{\eta_+}{\eta_-} \le e^{2\delta}, \qquad \frac{\pi(-y, 0)}{\pi(y, 0)} \le \frac{1 - \eta_-}{1 - \eta_+} \le e^{2\delta}. \tag{S2.3}$$

Substitution into eq 87 gives the sufficient condition eq 91. For $\varepsilon = 0.3$, $\kappa = 3$, and $\delta \le 0.55$, it follows from $e^{1.1} < 3.5$.

For the combined test, only the joint states with $sy = -1$ receive positive environmental influx, equal to $2\gamma\varepsilon\,\pi(s, r)$ by eq 85. Inserting this into eq 62 gives, for each target state,

$$\frac{C\left(\rho_{\mathrm{target}}(\cdot \mid s)\right)}{\gamma} = g(\varepsilon) + \kappa \sum_r (1 - \varepsilon)\, \pi(-s, r)\, \psi\left(\frac{2\varepsilon\, \pi(s, r)}{\kappa(1 - \varepsilon)\, \pi(-s, r)}\right). \tag{S2.4}$$

The stationary receptor probabilities follow from the same balance equations as $P_0$ in **Section S2.2** below. With $q_y = P(R = 1 \mid Y = y)$, one finds

$$q_\pm = \frac{a_\pm(a_\mp + b + \gamma) + \gamma a_\mp}{(a_+ + b + \gamma)(a_- + b + \gamma) - \gamma^2}, \pi(y, 1) = \frac{q_y}{2}, \pi(y, 0) = \frac{1 - q_y}{2}. \tag{S2.5}$$

Averaging eq S2.4 over $s = \pm 1$ with $p(s) = 1/2$ gives $\Sigma_{\mathrm{bound}}$ in eq 92. For $a_0/\gamma = b/\gamma = 2$, $\varepsilon = 0.3$ and $\kappa = 3$, evaluating it with outward-rounded interval arithmetic on 1000 equal contrast cells spanning $[0,0.55]$ gives an upper enclosure below 0.306821.

### S2.2 Information in the complete receptor history

Let $M_t$ be the conditional mean of $Y_t$ inferred from all receptor observations up to time $t$. The inferred environmental probabilities are $(1 \pm M_t)/2$. Define $\alpha = (a_+ + a_-)/2$ and $\chi = (a_+ - a_-)/2$. For an empty receptor, the conditional binding rate is $\alpha + \chi M_t$. At binding, Bayes’ rule gives

$$M_+ = \frac{\alpha M_- + \chi}{\alpha + \chi M_-}, \qquad \Delta M = \frac{\chi[1 - (M_-)^2]}{\alpha + \chi M_-}. \tag{S2.6}$$

Between events, environmental switching erases earlier evidence, while the absence of binding when the receptor is empty supplies evidence favoring the smaller binding rate. Together,

$$\frac{dM}{dt} = -2\gamma M - \mathbf{1}_{\{R=0\}}\chi(1 - M^2). \tag{S2.7}$$

Unbinding causes no instantaneous change in the inferred mean because its rate is independent of $Y$.

For $M^2$, each binding event contributes $2M\Delta M + (\Delta M)^2$. Multiplication by the conditional event frequency cancels the waiting-time contribution linear in $\chi$. At stationarity,

$$4\gamma\mathbb{E}[M^2] = \mathbb{E}\left[\mathbf{1}_{\{R=0\}}\frac{\chi^2(1 - M^2)^2}{\alpha + \chi M}\right]. \tag{S2.8}$$

This equation balances evidence supplied by receptor events against evidence lost through environmental switching.

The history gain in eq 89 is $\mathbb{E}[J(a_\tau M)]$. For the function $J$ defined in eq 70, the positive even-power series

$$J(x) = \sum_{n \geq 1} \frac{x^{2n}}{2n(2n - 1)} \tag{S2.9}$$

gives $J(a_\tau M) \leq J(a_\tau)M^2$. Maximizing the fraction in eq S2.8 over $|M| \leq 1$ therefore gives

$$G_{\text{hist}} \leq U_2(\delta) = J(a_\tau)\frac{\chi^2}{4\gamma}P_0\frac{\left(1 - m_b^2\right)^2}{\alpha + \chi m_b}. \tag{S2.10}$$

$$m_b = -\frac{\chi}{2\alpha + \sqrt{4\alpha^2 - 3\chi^2}}$$

$$P_0 = \frac{b(\alpha + b + 2\gamma)}{(a_- + b + \gamma)(a_+ + b + \gamma) - \gamma^2}$$

Here $P_0 = P(R = 0)$. It follows from balancing the two unbound states: $\left(a_y + b + \gamma\right)P(y, 0) - \gamma P(-y, 0) = b/2$. The value $m_b$ maximizes $(1 - m^2)^2/(\alpha + \chi m)$ and vanishes at zero contrast.

To bound the entire contrast interval without assuming monotonicity, divide it into cells with endpoints $d_-$ and $d_+$ and define $\alpha_\pm = a_0 \cosh d_\pm$ and $\chi_\pm = a_0 \sinh d_\pm$. The maximizing mean obeys $\chi/(4\alpha) \leq |m_b| \leq \chi/(4\alpha - \chi)$. Bounding the numerator and denominator separately gives

$$U_2(\delta) \leq J(a_\tau)\frac{{\chi_+}^2}{4\gamma}\frac{[1 - {\chi_-}^2/(16{\alpha_+}^2)]^2}{\alpha_- - {\chi_+}^2/(4\alpha_- - \chi_+)}\frac{b(\alpha_+ + b + 2\gamma)}{(a_0 e^{-d_+} + b + \gamma)(a_0 e^{d_-} + b + \gamma) - \gamma^2}. \tag{S2.11}$$

For the parameters in **Section 6.2**, all denominators are positive on 1000 equal cells spanning $[0, 0.55]$. Outward-rounded evaluation at 60 decimal digits gives $G_{\text{hist}} < 0.00951$ nats throughout the interval, more than 0.00163 nats below the target gain in eq 90.

A simpler bound follows by replacing $(1 - M^2)^2$ by one, $\alpha + \chi M$ by $\alpha - \chi$, and $P_0$ by $b/(b + a_-)$. It yields

$$G_{\text{hist}} \leq J(a_\tau) \frac{a_0 b e^{\delta} \sinh^2 \delta}{4\gamma(b + a_0 e^{-\delta})} = J(a_\tau) \frac{a_0 b}{4\gamma(b + a_0)} \delta^2 + O(\delta^3). \tag{S2.12}$$

This establishes the vanishing information supply at weak contrast for arbitrary positive receptor rates. It is an upper bound, not a claim that a finite physical memory attains it.